\documentclass{article}
\ifdefined\XeTeXversion
  \usepackage[OT1]{fontenc}
\fi
\usepackage{microtype,graphicx,booktabs,amsmath,amssymb}
\usepackage{tikz,pgfplots,float}
\usepackage{tabularx,colortbl}
\pgfplotsset{compat=1.18}
\definecolor{swblue}{HTML}{245787}
\definecolor{swteal}{HTML}{09685E}
\usepackage{algorithm,algorithmic}
\usepackage{hyperref}
\usepackage[preprint]{icml2027}
\hypersetup{pdfsubject={Preprint on generative recommendation}}
\icmltitlerunning{Parallel Mixtures for Generative Recommendation}
\makeatletter
\renewcommand{\printAffiliationsAndNotice}[1]{%
  \global\icml@noticeprintedtrue
  {\let\thefootnote\relax\footnotetext{\hspace*{-\footnotesep}%
    \forloop{@affilnum}{1}{\value{@affilnum}<\numexpr\value{@affiliationcounter}+1\relax}{%
      \textsuperscript{\arabic{@affilnum}}\csname @affilname\the@affilnum\endcsname\enspace}%
    \par\smallskip\Notice@String}}}
\makeatother
\begin{document}
\twocolumn[
\icmltitle{Replacing Serial Denoising with Parallel Mixtures for~Generative~Recommendation}
\begin{icmlauthorlist}
\icmlauthor{Siran Chen}{tencent}
\icmlauthor{Songming Zhang}{nju}
\icmlauthor{Yunqi Mi}{tencent}
\icmlauthor{Yuxiao Luo}{polyu}
\\[2pt]
\icmlauthor{Beibei Kong}{tencent}
\icmlauthor{Lei Cheng}{tencent}
\icmlauthor{Chengxiang Zhuo}{tencent}
\icmlauthor{Zang Li}{tencent}
\end{icmlauthorlist}
\icmlaffiliation{tencent}{Tencent, China}
\icmlaffiliation{nju}{Nanjing University, China}
\icmlaffiliation{polyu}{The Hong Kong Polytechnic University, Hong Kong}

\icmlkeywords{generative recommendation, discrete diffusion, efficient inference}
\vskip 0.3in
]
\printAffiliationsAndNotice{}
\begin{abstract}

The dominant generative recommenders rely on serial decoding. They either emit discrete semantic identifiers (SIDs) autoregressively or recover them via multi-step denoising. Discrete diffusion improves generation consistency under bidirectional context.
Yet inference remains sequential, requiring repeated backbone evaluations and incurring growing computational costs as the number of denoising steps or beam width increases.
To address this,
we propose \textbf{SwiftDiff}, a one-pass diffusion framework that shifts the modeling of cross-position dependence from serial denoising depth to parallel width. At its core, Joint User-Conditioned Mixture Prediction (JUMP) models the joint SID distribution through a user-conditioned mixture of parallel branches sharing a single backbone evaluation. FlashJUMP enables efficient full-catalog scoring through fused GPU operators, while History-Aware Tilting (HAT) further refines the distribution toward preferences learned from historical behavior.
On six Amazon benchmarks, SwiftDiff achieves superior accuracy at orders-of-magnitude lower latency. Moreover, JUMP generalizes well as a plug-and-play decoder, accelerating three diffusion backbones by 23--140$\times$ without accuracy loss.

\end{abstract}

\section{Introduction}
\begin{figure}[t]
\centering
\includegraphics[width=0.9\columnwidth]{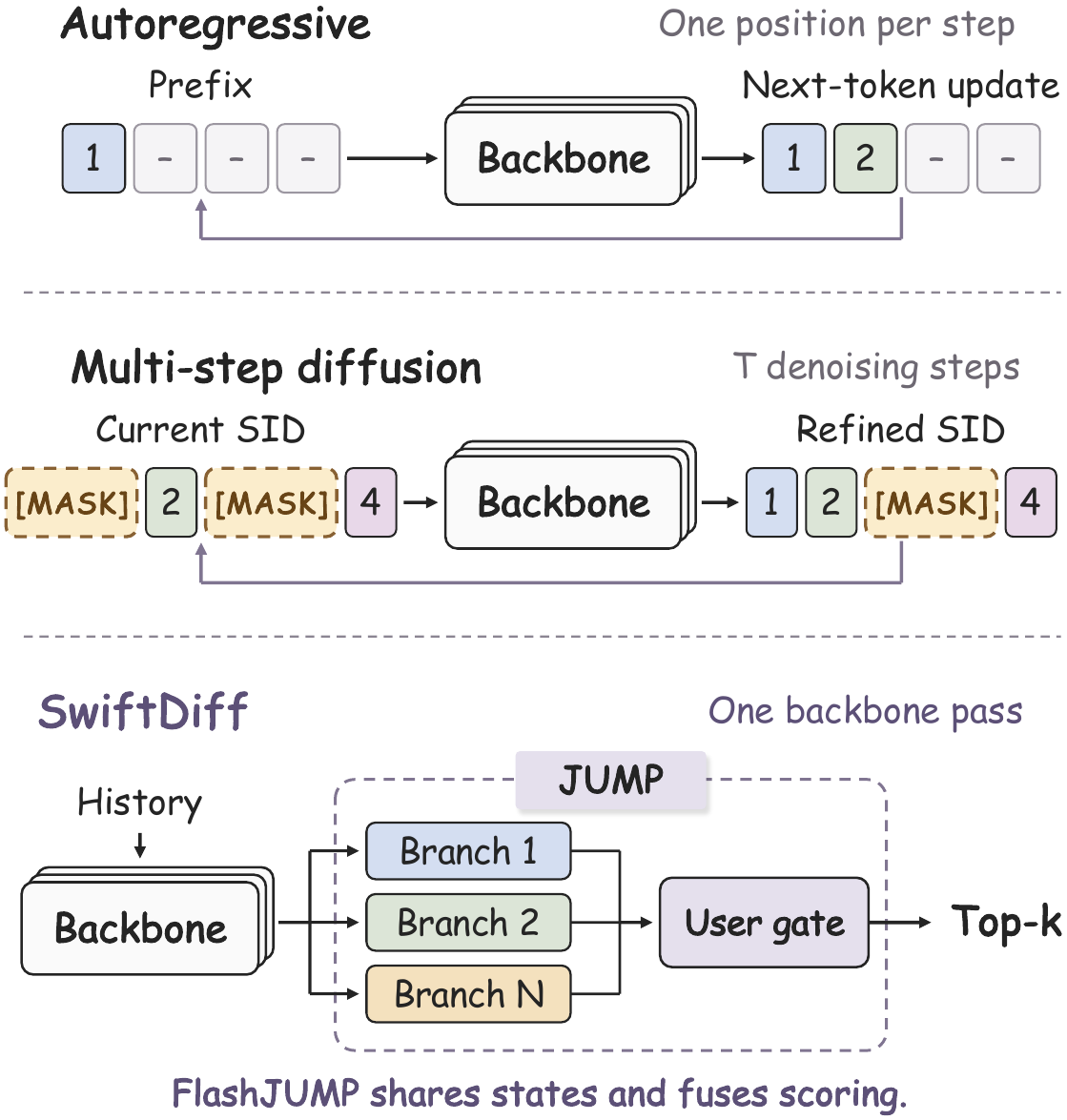}
\vspace{-4pt}
\caption{\textbf{From serial depth to parallel width.}
SwiftDiff replaces sequential decoding with one-pass joint prediction.
}\label{fig:joint}
\vspace{-12pt}
\end{figure}

Generative recommendation represents each item as a short sequence of discrete
semantic identifiers (SIDs) and generates the next item's code directly,
turning recommendation from candidate scoring into sequence generation
\citep{rajput2023,actionpiece2025}.
Within this paradigm, diffusion models generate recommendations by iterative
denoising, gradually recovering target items or SID sequences from random noise
\citep{diffurec,shah2025maskgr,mu2026mdgr}.
Unlike prior next-token prediction methods that generate SID tokens sequentially
from left to right~\citep{lcrec,letter},
they predict positions in parallel under bidirectional context and
refine them iteratively, which mitigates early error propagation and improves
the overall consistency of the generation.

Efficiency, however, remains the main bottleneck of diffusion recommenders in real-world application.
Early methods that denoise in a continuous embedding space often require hundreds to thousands of steps, e.g., DreamRec~\citep{dreamrec} with 1,000 steps.
Discrete diffusion recommenders reduce this to a few rounds, (e.g., 4 rounds in LLaDA-Rec \citep{shi2026}), yet inference remains inherently serial: each round waits for the previous one and reruns the backbone, and beam search multiplies the work by the beam width (Figure~\ref{fig:joint}).
To improve efficiency, prior work shortens the denoising trajectory:
TA-Rec \citep{mao2025tarec} enforces consistency across adjacent steps for one-step generation,
APD~\citep{israel2025apd} unmasks a variable number of tokens per round to reduce the round number;
and Di4C~\citep{hayakawa2025} distills multiple transitions into fewer steps.
Because these approaches treat the multi-step trajectory itself as the approximation target,
their quality is bounded by the serial process they imitate.
Moreover, APD and Di4C target language generation and TA-Rec relies on smoothness in continuous embedding spaces, making them unsuitable for SID-based discrete diffusion recommenders such as DiffGRM \citep{liu2026}.

We revisit the role of the denoising trajectory in recommendation. Unlike open-ended image or text generation, next-item recommendation ranks a finite, known candidate catalog and depends only on the terminal joint distribution rather than intermediate denoising states.
This observation motivates capturing cross-position dependence among SID tokens directly in a single forward pass. Realizing one-pass joint recommendation, however, poses three challenges:
First, \textit{how to build joint dependence}.
Predicting each position separately in one step assumes that the positions are conditionally independent, so probability is assigned to crossed codes assembled from fragments of different items.
Second, \textit{how to balance expressiveness and efficiency}.
While one-pass decoding accelerates inference by eliminating iterative rounds~\citep{wang2026onegr},
preserving recommendation quality requires stronger expressiveness to model
joint dependence in one step, which introduces extra computational cost.
How to gain this expressiveness without losing the speedup remains a key challenge.
Third, \textit{how to efficiently translate joint predictions
into item rankings}.
Multi-round decoders progressively narrow the search space
through beam search over partial codes.
Without these intermediate steps, one-pass decoding must
score complete item codes directly.
Evaluating joint probabilities across a large candidate
catalog can therefore become a new inference bottleneck.

\begin{figure}[t]
\centering
\resizebox{.96\columnwidth}{!}{%
\begin{tikzpicture}[font=\sffamily\footnotesize]
\definecolor{swift}{HTML}{373D68}
\definecolor{grm}{HTML}{A36921}
\definecolor{llada}{HTML}{365E80}
\definecolor{diffu}{HTML}{19766D}
\definecolor{rpg}{HTML}{895D80}
\definecolor{tiger}{HTML}{59626D}
\begin{semilogxaxis}[
  width=202pt,height=127pt,scale only axis,
  xmin=.25,xmax=200,ymin=.060,ymax=.1035,
  xtick={.3,1,10,100},xticklabels={0.3,1,10,100},
  ytick={.06,.07,.08,.09,.10},scaled y ticks=false,
  yticklabels={0.06,0.07,0.08,0.09,0.10},
  xlabel={Single-request latency (ms, log scale)},ylabel={Recall@10},
  axis lines*=left,axis line style={black!55},tick align=outside,
  tick style={black!55},minor tick num=0,major tick length=2pt,
  grid=major,grid style={black!12,thin},clip=false,
  pair/.style={line width=.8pt,densely dotted,line cap=round,mark size=2.3pt,
    mark options={solid,fill=white,line width=.85pt},mark indices={1}},
  adapted/.style={only marks,mark size=2.3pt,mark options={solid}},
  /tikz/gain/.style={below=2pt,inner sep=1pt,font=\sffamily\bfseries\footnotesize},
  /tikz/jumptext/.style={inner sep=1pt,font=\sffamily\itshape\scriptsize}]
\node[swift,inner sep=0pt] at (rel axis cs:.050,.894) {\large$\bigstar$};
\node[swift,right=4pt,font=\sffamily\bfseries\small] at (rel axis cs:.050,.894) {SwiftDiff};
\node[fill=rpg,rotate=45,inner sep=2.1pt] at (rel axis cs:.451,.322) {};
\node[rpg,above right=1pt] at (rel axis cs:.451,.322) {RPG};
\node[tiger,inner sep=0pt] at (rel axis cs:.754,.110) {$\blacktriangle$};
\node[tiger,right=2pt] at (rel axis cs:.754,.110) {TIGER};
\addplot[pair,grm,mark=diamond*] coordinates {(17.60,.0876) (.77,.0885)}
  node[pos=.5,gain] {23$\times$};
\addplot[adapted,grm,mark=diamond*] coordinates {(.77,.0885)};
\node[grm,right=3pt] at (axis cs:17.60,.0876) {DiffGRM};
\node[grm,jumptext,above right=2pt] at (axis cs:.77,.0885) {+ JUMP};
\addplot[pair,llada,mark=square*] coordinates {(20.02,.0710) (.37,.0757)}
  node[pos=.62,gain] {54$\times$};
\addplot[adapted,llada,mark=square*] coordinates {(.37,.0757)};
\node[llada,above right=2pt,xshift=-7pt,yshift=2pt] at (axis cs:20.02,.0710) {LLaDA-Rec};
\node[llada,jumptext,above right=2pt] at (axis cs:.37,.0757) {+ JUMP};
\addplot[pair,diffu,mark=*] coordinates {(121.61,.0679) (.87,.0681)}
  node[pos=.5,gain] {140$\times$};
\addplot[adapted,diffu,mark=*] coordinates {(.87,.0681)};
\node[diffu,anchor=south east,inner sep=1pt,xshift=11pt,yshift=3pt] at (axis cs:121.61,.0679) {DiffuRec};
\node[diffu,jumptext,below right=2pt] at (axis cs:.87,.0681) {+ JUMP};
\end{semilogxaxis}
\draw[black!70,thick,densely dotted] (88pt,136pt) -- (114pt,136pt);
\draw[black!75,thick,fill=black!75] (88pt,136pt) circle (2.2pt) node[left=3pt] {+ JUMP};
\draw[black!75,thick,fill=white] (114pt,136pt) circle (2.2pt) node[right=3pt] {Original};
\end{tikzpicture}%
}
\vspace{-4pt}
\caption{\textbf{Accuracy versus inference speed.} Recall@10 against single-request latency across generative recommenders.}\label{fig:tradeoff}
\vspace{-10pt}
\end{figure}
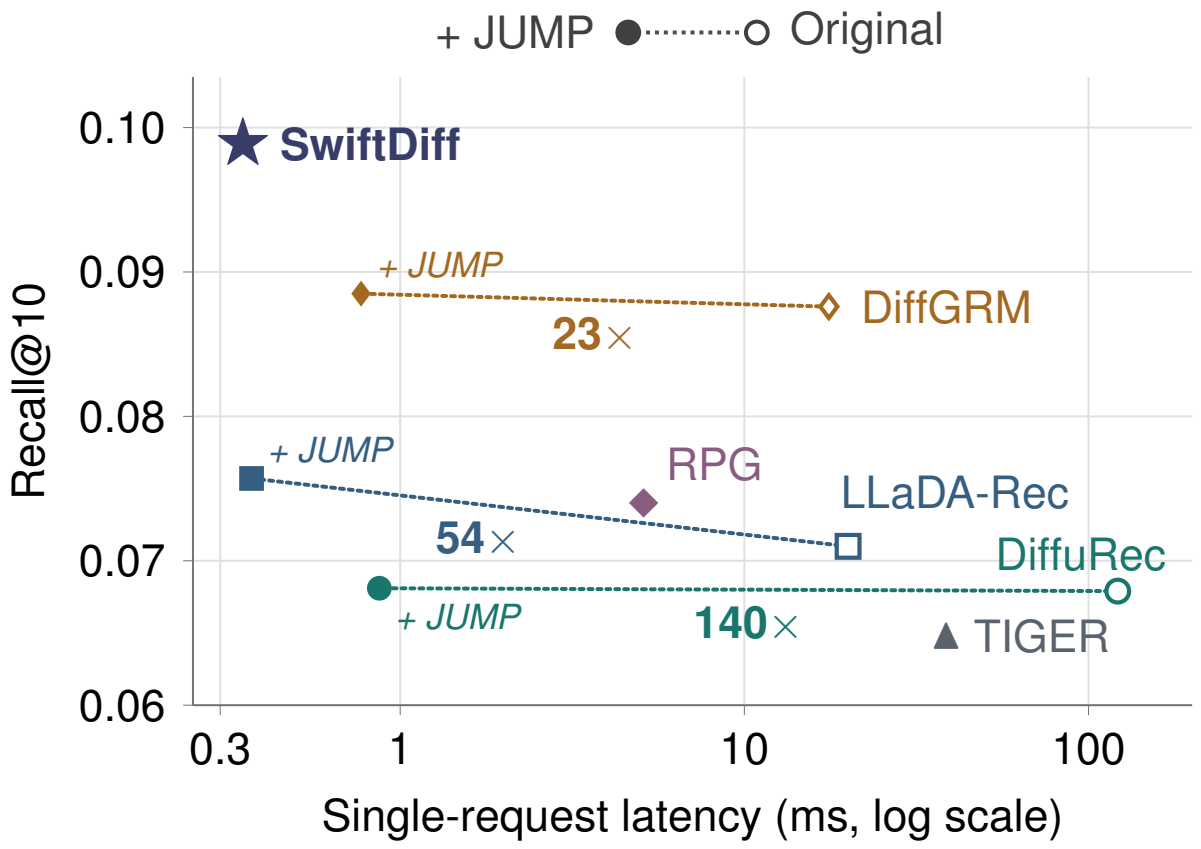

To resolve the trade-off,
we propose \textbf{SwiftDiff}, a one-pass diffusion framework that shifts the expression of joint dependence from serial depth to parallel width.
Specifically, we introduce ~\emph{Joint User-conditioned Mixture Prediction (JUMP)}, where multiple parallel branches share a single backbone pass and each predicts a factorized distribution over SID positions.
A user-conditioned gate mixes these factorized distributions, inducing cross-position dependence by marginalizing over a shared latent variable.
Thus, expressiveness grows with parallel width rather than
serial depth. We further show that, for a fixed user history, at most $k$
branches suffice to realize any prescribed top-$k$ ranking,
independently of the codebook size.
To facilitate parallel prediction, we construct SIDs through
spherical quantization in orthogonal subspaces, avoiding
the sequential coupling introduced by residual quantization~\citep{lee2022rqvae}.
While JUMP captures diverse user preferences through latent modes, its gate reweights entire branches, limiting fine-grained adjustments within each mode.
We therefore introduce \emph{History-Aware Tilting (HAT)},
which exponentially tilts the joint distribution using
learned historical preferences and position-wise SID
matches between candidates and historical items.
Finally, \emph{FlashJUMP} reuses shared history states
and fuses code lookup, position-wise accumulation,
branch reduction, and tilting into a single GPU scan,
delivering exact full-catalog rankings while improving speed.

We conduct extensive experiments on six Amazon datasets and different backbones to show the effectiveness of our method, and
our main contributions are as follows:
\begin{itemize}
\setlength{\itemsep}{1pt}
\setlength{\parskip}{0pt}
\item
We show that cross-position dependence in discrete diffusion recommendation can be modeled through parallel width in a single forward pass. We further establish a separation between the width required for exact distribution
recovery and top-$k$ ranking.
\item
We propose SwiftDiff, a novel one-pass diffusion framework for generative recommendation centered on mixture-based joint decoding,
and it performs exact full-item scoring in a single fused scan,
which significantly accelerates inference speed and boosts recommendation performance.
\item
We show that JUMP/FlashJUMP could serve as a plug-and-play decoder across different diffusion recommenders,
achieving 23--140$\times$ inference speedups while preserving accuracy,
which demonstrates the generality and effectiveness of our method.
\end{itemize}

\section{Related Work}
\paragraph{Diffusion-based recommendation.}
Generative recommendation represents items by SIDs and generates the code of the next item directly.
Early methods decode the target code autoregressively from left to right~\citep{rajput2023,letter},
and later work refines hierarchical decoding \citep{zeng2026} or generates long codes in parallel \citep{hou2025}.
Diffusion models offer an alternative generative paradigm in two forms. Continuous diffusion recommenders perturb the target embedding and recover it by iterative denoising~\citep{dreamrec,diffurec}.
Discrete diffusion recommenders operate on semantic identifiers directly~\citep{anr2026}: LLaDA-Rec generates codes in parallel with bidirectional masking and adaptive-order beam search \citep{shi2026}, and DiffGRM commits confident positions first and recovers the rest over rounds \citep{liu2026}.
However, all these methods rely on multi-round denoising to express the dependence among code positions, so their inference cost grows with the number of rounds and the beam width.

\begin{figure*}[t]
\centering
\includegraphics[width=0.9\textwidth]{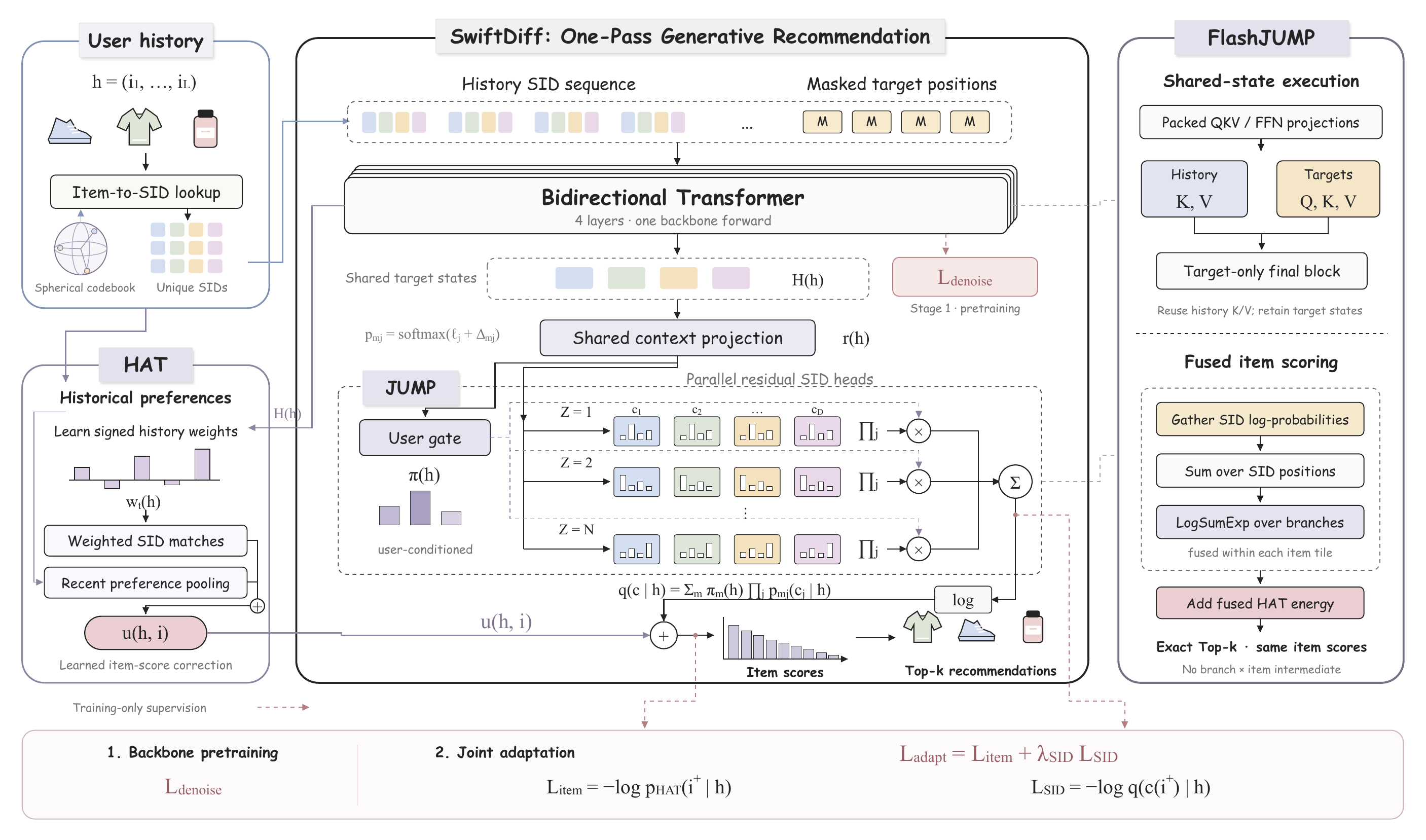}
\vspace{-6pt}
\caption{\textbf{Overview of SwiftDiff.}
The backbone encodes user history once, and JUMP captures joint SID dependencies through user-gated parallel branches. History-aware tilting refines the resulting distribution using learned historical preferences, while FlashJUMP reuses shared states and fuses scoring operations to enable efficient one-pass ranking.
}
\label{fig:method}
\end{figure*}

\paragraph{Acceleration in diffusion models.}
Previous work mainly accelerated diffusion by shortening the denoising trajectory.
For continuous diffusion, deterministic samplers reduce the number of steps \citep{ddim}, while progressive distillation \citep{progdistill} and consistency models \citep{consistency} reduce sampling to a few steps.
For discrete diffusion, APD adapts how many positions are decoded in parallel at each round \citep{israel2025apd}, and Di4C uses mixtures to model dimensional correlations while distilling multiple transitions into fewer steps \citep{hayakawa2025}.
In recommendation, TA-Rec regularizes adjacent denoising steps to be consistent and generates in one step \citep{mao2025tarec}, but only in continuous scenarios.
SPRINT \citep{cai2026sprint} reaches single-step generation by learning an average probability velocity with a contrastive SID-level objective,
OneChord \citep{li2026onechord} follows it with scheduled distillation.
However, both inherit non-unique OPQ codes, leaving colliding items indistinguishable and degrading item-level accuracy. In contrast, SwiftDiff assigns unique codes and directly parameterizes the terminal distribution as a nonnegative CP decomposition \citep{kolda2009}, coupling positions in one pass with bounded width.

\section{Method}\label{sec:method}

\subsection{Overview}\label{sec:design}
As illustrated in Figure~\ref{fig:method}, SwiftDiff replaces serial denoising with parallel joint prediction.
Given a user history $h=(i_1,\ldots,i_L)$, the backbone runs once to produce shared target representations.
JUMP combines $N$ parallel branches through a user-conditioned gate, capturing cross-position dependence through a shared latent mode.
HAT refines item scores using learned historical preferences, while FlashJUMP fuses scoring operations to efficiently rank candidate items without iterative decoding or beam search.

\subsection{Joint User-conditioned Mixture Prediction}
\label{sec:jump}

Each item $i$ is represented by a fixed SID
$c(i)=(c_1(i),\ldots,c_D(i))$, where $c_j(i)\in\mathcal V_j$.
We adopt spherical quantization in orthogonal subspaces
to construct unique SIDs (Appendix~\ref{app:codes}).
Given a history $h$, we concatenate its SIDs with $D$ masked target
positions and process them through a four-layer bidirectional Transformer.
Bidirectional self-attention allows each target position to read
the entire observed history.
The resulting target states $H(h)\in\mathbb R^{D\times d}$ are aggregated
through layer normalization and a shared nonlinear projection:
\begin{equation}
r(h)=\operatorname{GELU}\bigl(W_s\operatorname{LN}(\operatorname{vec}H(h))+b_s\bigr).
\label{eq:shared_context}
\end{equation}
All branches share the same backbone and context projection,
so increasing $N$ only expands the output projections.

JUMP introduces a latent mode $Z\in\{1,\ldots,N\}$ shared across
all SID positions.
A user-conditioned gate predicts the mode probabilities,
while each branch produces position-wise SID token distributions:
\begin{equation}
\begin{aligned}
\pi(h)&=\operatorname{softmax}(W_g r(h)+b_g),\\
p_{mj}(\cdot\mid h)
&=\operatorname{softmax}
\bigl(\ell_j(h)+W_{mj}r(h)+b_{mj}\bigr),
\end{aligned}
\label{eq:jump_heads}
\end{equation}
where $\ell_j(h)$ denotes the backbone's SID token logits at position $j$.
The branch-specific projections therefore learn residual adjustments
to a shared prediction.
Conditioned on $Z=m$, the positions factorize; marginalizing over $Z$
yields the joint distribution
\begin{equation}
q(c\mid h)
=\sum_{m=1}^{N}\pi_m(h)
\prod_{j=1}^{D}p_{mj}(c_j\mid h).
\label{eq:joint}
\end{equation}
This is an $N$-component nonnegative CP decomposition of the joint
code probability tensor, with one rank-one component per branch
\citep{kolda2009,johndrow2017tensor}.
The modes and their weights are learned from next-item supervision
without explicit intent labels.

Although positions are independent within each branch, they need
not be independent after the branches are combined.
For SID tokens $a$ and $b$ at distinct positions $j$ and $\ell$,
suppressing the conditioning on $h$,
\begin{equation}
\begin{aligned}
&q(c_j=a,c_\ell=b)-q(c_j=a)q(c_\ell=b)\\
&\qquad =
\operatorname{Cov}_{m\sim\pi}
\bigl[p_{mj}(a),p_{m\ell}(b)\bigr].
\end{aligned}
\label{eq:paircov}
\end{equation}
Thus, dependence arises from how SID token preferences co-vary
across modes, rather than from sequential conditioning.
When $N=1$, JUMP reduces to a single product distribution;
increasing $N$ allows distinct combinations of preferences
to coexist in the mixture.
All branch predictions and gate weights are computed in parallel,
so joint expressiveness grows with branch width without adding
backbone evaluations.

\begin{figure}[t]
\centering
\includegraphics[width=\columnwidth]{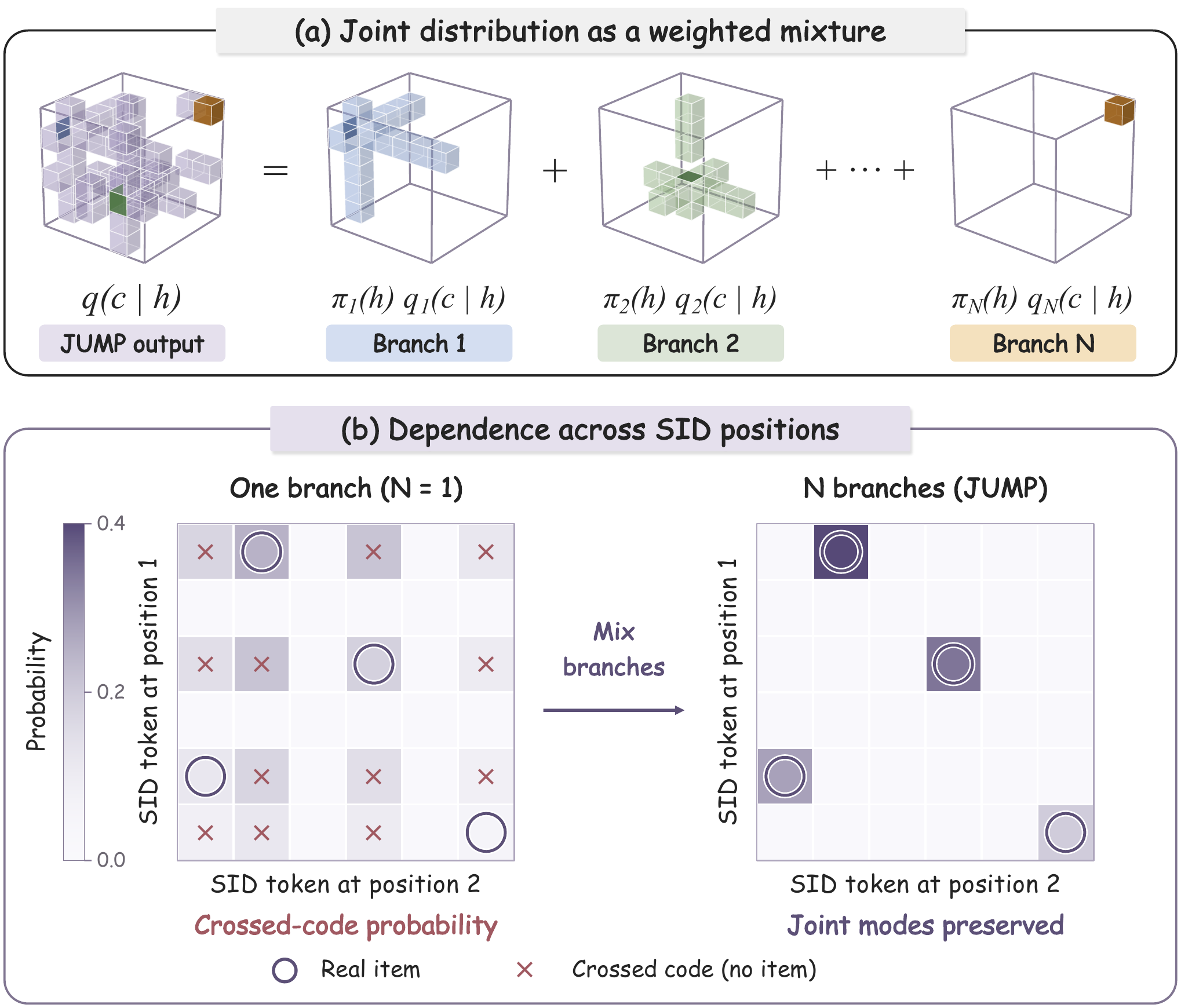}
\vspace{-4pt}
\caption{\textbf{Joint dependence from parallel width.} (a) JUMP combines branch distributions through user-conditioned weights. (b) Independent prediction spreads mass onto crossed codes, whereas a mixture preserves distinct joint modes. Both illustrative heatmaps share a probability scale; darker cells indicate higher probability.}
\label{fig:cross}
\end{figure}

Figure~\ref{fig:cross} illustrates how mixing branches preserves joint modes that independent prediction cannot capture.

\label{sec:theory}
The shared-mode construction raises two questions: what dependence a single branch cannot represent, and how much width is needed to recover it. We analyze both at a fixed history $h$, suppressing the conditioning for clarity. The following results characterize distributional capacity; Section~\ref{sec:retrieve} addresses the width sufficient for ranking. Detailed derivations are in Appendix~\ref{app:derivations}.

\textbf{Proposition 1 (Factorization gap).}
Let $P$ be a joint SID distribution with marginals $P_j$. For any positive product distribution $v(c)=\prod_j v_j(c_j)$,
\begin{equation}
 \mathrm{KL}(P\,\|\,v)=\mathrm{TC}(P)+\sum_j\mathrm{KL}(P_j\,\|\,v_j),
 \label{eq:tc}
\end{equation}
where $\mathrm{TC}(P)=\sum_j H(P_j)-H(P)$ is the total correlation~\citep{watanabe1960tc} and $H$ denotes entropy. Thus, even exact marginal predictions leave a distributional error of $\mathrm{TC}(P)$. JUMP relaxes this factorization constraint through the shared latent mode, allowing cross-position dependence to be represented within one pass.

\textbf{Proposition 2 (Representation rank).}
For any partition of the SID positions into two groups, let $Q$ be the corresponding matrix unfolding of the JUMP probability tensor. Each branch contributes a rank-one matrix, giving
\begin{equation}
 \operatorname{rank}(Q)\le N.
 \label{eq:rank}
\end{equation}
Consequently, exact recovery of $P$ requires at least as many branches as the largest rank of its matrix unfoldings. Conversely, fixing the first $D-1$ SID tokens in each branch and modeling the remaining conditional distribution gives a finite representation with at most $\prod_{j=1}^{D-1}|\mathcal V_j|$ branches, allowing degenerate branch distributions. These bounds characterize the capacity controlled by $N$, while all branches continue to share a single backbone evaluation.

\subsection{History-Aware Tilting}\label{sec:train}\label{sec:hat}
JUMP captures heterogeneous preferences by marginalizing over shared latent modes. Its user-conditioned gate reweights entire branch distributions, so changing a mode's importance affects a group of candidate items together. Historical evidence can be more local: an observed interaction may support or suppress particular candidates within the same mode. HAT complements this mixture with a candidate-dependent correction, refining item preferences without increasing branch width or introducing another backbone evaluation.

HAT first measures how a candidate agrees with each observed item across SID positions. Writing $m_j(i,i_t)=\mathbf 1\{c_j(i)=c_j(i_t)\}$, we use a centered product kernel:
\begingroup
\setlength{\abovedisplayskip}{6pt}
\setlength{\belowdisplayskip}{6pt}
\setlength{\abovedisplayshortskip}{6pt}
\setlength{\belowdisplayshortskip}{6pt}
\begin{equation}
 k(i,i_t)=\prod_j\big[1-\sigma_j+\sigma_j m_j(i,i_t)\big]-\prod_j(1-\sigma_j).
\label{eq:hat_kernel}
\end{equation}
\endgroup
The product accumulates agreement across positions, while centering removes the response when no positions match. With $0<\sigma_j<1$, the response is largest for an exact repeat. Signed weights $w_t(h)$, predicted from the shared user context, determine whether each interaction should promote or suppress the candidate. Thus, the same SID structure that couples positions in JUMP also localizes historical corrections to compatible items.

SID overlap alone does not describe the direction of a user's evolving preference. HAT therefore also pools learned item representations $v_t\in\mathbb R^{d_v}$ over a recent-history window $\mathcal R(h)$:
\begin{equation}
\begin{aligned}
 e_t&=\boldsymbol w^\top v_t+b_t+\gamma\cos(v_t,v_L),\\
 a_t&=\operatorname{softmax}_{t\in\mathcal R(h)}(e_t),\\
 r_{\mathrm{recent}}(h,i)
 &=\frac{(W\sum_{t\in\mathcal R(h)}a_tv_t)^\top v_i}{\sqrt{d_v}}+b_i.
\end{aligned}
\label{eq:hat_preference}
\end{equation}
Content, recency, and alignment with the latest interaction jointly determine the pooled preference. Together with analogous pools of earlier interactions and additional preference directions, this forms $r_{\mathrm{pref}}(h,i)$; the full construction is given in Appendix~\ref{app:details}.
The two forms of evidence define a history-dependent energy that exponentially tilts JUMP's complete-SID probability:
\begin{equation}
\begin{aligned}
 u(h,i)&=\sum_{t=1}^{L}w_t(h)\,k(i,i_t)+r_{\mathrm{pref}}(h,i),\\
 p_{\mathrm{HAT}}(i\mid h)
 &=\frac{q(c(i)\mid h)\exp u(h,i)}
 {\sum_{a\in\mathcal I}q(c(a)\mid h)\exp u(h,a)}.
\end{aligned}
\label{eq:hat_tilt}
\end{equation}
Tilting acts on the joint probability after mode marginalization. Because $u(h,i)$ is shared across branches for a fixed item, it cancels from the posterior responsibility of each mode:
\begin{equation}
 p_{\mathrm{HAT}}(Z=m\mid i,h)
 =\frac{\pi_m(h)\prod_jp_{mj}(c_j(i)\mid h)}{q(c(i)\mid h)}.
\label{eq:hat_responsibility}
\end{equation}
HAT therefore adjusts relative item preference while retaining JUMP's mode attribution for each candidate. Its parameters are learned through next-item supervision, and the correction is evaluated together with joint scoring, preserving the single-pass computation.

\subsection{FlashJUMP: Efficient Joint Inference}\label{sec:retrieve}\label{sec:kernel}
FlashJUMP accelerates one-pass inference through
shared-state backbone execution and fused mixture scoring.

Within each backbone layer, history keys and values are computed once and reused by all target queries. All $N$ branches consume the resulting target representations, so increasing width requires no additional history encoding or attention pass. We pack compatible projections that share inputs, including QKV projections, into larger matrix multiplications and combine compatible feed-forward operations to reduce intermediate writes and kernel launches. Since JUMP reads only target outputs, the final block computes queries and feed-forward updates only at target positions, retaining history keys and values for attention. Earlier blocks preserve the full bidirectional interaction. This removes unused final-layer history updates without changing the target computation.

JUMP's mixture structure also determines the scoring operator. For candidate $i$, its branch contributions and final score are
\begingroup
\setlength{\abovedisplayskip}{6pt}
\setlength{\belowdisplayskip}{6pt}
\setlength{\abovedisplayshortskip}{6pt}
\setlength{\belowdisplayshortskip}{6pt}
\begin{equation}
\begin{aligned}
 \ell_m(i)&=\log\pi_m+\sum_j\log p_{mj}\big(c_j(i)\big),\\
 s_i&=\operatorname{logsumexp}_m\ell_m(i)+u(h,i).
\end{aligned}
\label{eq:score}
\end{equation}
\endgroup
A direct tensor implementation expands SID-token probabilities across candidates before reducing positions and branches. Our fused CUDA operator instead processes item tiles: it gathers the required token probabilities, accumulates each branch's complete-SID log likelihood, and performs a stable log-sum-exp reduction on chip. The HAT correction is accumulated into the same item score.
This avoids materializing the full intermediate tensor. Increasing \(N\) adds scoring computation without repeating the backbone evaluation or writing per-item branch scores to global memory.

\begin{table*}[t]
\begingroup
\newcommand{\ms}[2]{\begin{tabular}[c]{@{}c@{}}\rule{0pt}{9.5pt}\textbf{#1}\\[-2.0pt]{\color{black!55}\fontsize{5.2}{6}\selectfont $\pm$#2}\rule[-2.5pt]{0pt}{0pt}\end{tabular}}
\newcommand{\imp}[1]{\textcolor{swteal}{\fontsize{7.0}{7.5}\selectfont +#1\%}}
\caption{\textbf{Next-item recommendation on Amazon Reviews 2014.} \textbf{Bold} and \underline{underlined} mark first and second. Relative improvements (\emph{Improv.}) are over the strongest published baseline; SwiftDiff significantly outperforms all baselines ($t$-test, $p<0.05$).}\label{tab:amazon2014}
\centering\footnotesize
\renewcommand{\arraystretch}{1.00}
\setlength{\tabcolsep}{1.5pt}
\begin{tabularx}{\textwidth}{@{}>{\hspace{2pt}}l>{\hspace{5pt}\centering\arraybackslash}X*{3}{>{\centering\arraybackslash}X}p{5pt}*{4}{>{\centering\arraybackslash}X}p{5pt}*{4}{>{\centering\arraybackslash}X}@{}}
\toprule
& \multicolumn{4}{c}{\textbf{Beauty}} && \multicolumn{4}{c}{\textbf{Sports and Outdoors}} && \multicolumn{4}{c}{\textbf{Toys and Games}}\\
\cmidrule(lr){2-5}\cmidrule(lr){7-10}\cmidrule(l){12-15}
Model & R@5 & N@5 & R@10 & N@10 && R@5 & N@5 & R@10 & N@10 && R@5 & N@5 & R@10 & N@10\\
\midrule
SASRec & 0.0387 & 0.0249 & 0.0605 & 0.0318 && 0.0233 & 0.0154 & 0.0350 & 0.0192 && 0.0463 & 0.0306 & 0.0675 & 0.0374\\
TIGER & 0.0454 & 0.0321 & 0.0648 & 0.0384 && 0.0264 & 0.0181 & 0.0400 & 0.0225 && 0.0521 & 0.0371 & 0.0712 & 0.0432\\
HSTU & 0.0469 & 0.0314 & 0.0704 & 0.0389 && 0.0258 & 0.0165 & 0.0414 & 0.0215 && 0.0433 & 0.0281 & 0.0669 & 0.0357\\
VQ-Rec & 0.0457 & 0.0317 & 0.0664 & 0.0383 && 0.0208 & 0.0144 & 0.0300 & 0.0173 && 0.0497 & 0.0346 & 0.0737 & 0.0423\\
ActionPiece & 0.0511 & 0.0340 & 0.0775 & 0.0424 && 0.0316 & 0.0205 & 0.0500 & 0.0264 && 0.0559 & 0.0398 & 0.0760 & 0.0463\\
RPG & 0.0550 & 0.0381 & 0.0809 & 0.0464 && 0.0314 & 0.0216 & 0.0463 & 0.0263 && 0.0592 & 0.0401 & 0.0869 & 0.0490\\
DiffGRM & 0.0603 & 0.0414 & 0.0876 & 0.0502 && 0.0363 & 0.0245 & \underline{0.0550} & 0.0305 && 0.0618 & 0.0455 & 0.0834 & 0.0524\\
BARGE & \underline{0.0654} & \underline{0.0460} & \underline{0.0927} & \underline{0.0547} && \underline{0.0369} & \underline{0.0252} & 0.0544 & \underline{0.0308} && --- & --- & --- & ---\\
FLASH & 0.0576 & 0.0402 & 0.0832 & 0.0489 && 0.0337 & 0.0237 & 0.0487 & 0.0285 && \underline{0.0650} & \underline{0.0459} & \underline{0.0914} & \underline{0.0544}\\
AST-V2 & 0.0512 & 0.0351 & 0.0751 & 0.0428 && 0.0309 & 0.0203 & 0.0462 & 0.0251 && 0.0527 & 0.0345 & 0.0794 & 0.0431\\
\specialrule{\lightrulewidth}{0.55ex}{0pt}
\rowcolor{swteal!10}
\textbf{SwiftDiff} & \ms{0.0698}{0.0015} & \ms{0.0478}{0.0007} & \ms{0.0989}{0.0012} & \ms{0.0562}{0.0006} && \ms{0.0396}{0.0003} & \ms{0.0268}{0.0002} & \ms{0.0577}{0.0005} & \ms{0.0326}{0.0002} && \ms{0.0701}{0.0011} & \ms{0.0490}{0.0006} & \ms{0.0990}{0.0007} & \ms{0.0582}{0.0004}\\
\rowcolor{gray!8}
\rule[-3.2pt]{0pt}{10.5pt}\quad\emph{Improv.} & \imp{6.8} & \imp{3.9} & \imp{6.7} & \imp{2.7} && \imp{7.3} & \imp{6.4} & \imp{4.9} & \imp{5.8} && \imp{7.8} & \imp{6.7} & \imp{8.3} & \imp{7.1}\\
\specialrule{\heavyrulewidth}{0pt}{0pt}
\end{tabularx}
\endgroup
\vspace{-6pt}
\end{table*}

The reduction retains every branch's contribution to every candidate, preserving the joint score rather than approximating it with branch-wise shortlists. Exact top-$k$ retrieval follows by merging each tile's top $k$: any discarded item already has $k$ items ahead of it within its tile, under a consistent tie-breaking rule. Finally, we replay the fixed execution schedule to reduce host-side launch overhead. Together, these operations translate JUMP's parallel width into efficient inference while preserving its scoring rule; numerical ranking checks are reported in Appendix~\ref{app:jumpchecks}.
Width also matters less for ranking than for representation: preserving any top-$k$ list requires at most $k$ branches, independently of the codebook size (Proposition~3, Appendix~\ref{app:rankwidth}).

\subsection{Two-Stage Training Objective}\label{sec:objective}
Training proceeds in two stages. We first pretrain the backbone using the denoising objective, denoted by $\mathcal L_{\mathrm{denoise}}$, following the underlying diffusion recommender \citep{shi2026}. This stage learns history-conditioned representations by recovering masked SID tokens. The denoising objective is inherited from the backbone; single-pass joint prediction is learned in the subsequent adaptation stage.
Given the pretrained backbone, all $D$ target SID positions are masked to match one-pass inference, and the backbone, JUMP, and HAT are jointly fine-tuned on training pairs $(h,i^+)$ via
\begin{equation}
\mathcal{L}_{\mathrm{adapt}}
=\mathcal{L}_{\mathrm{item}}+\lambda_{\mathrm{SID}}\,\mathcal{L}_{\mathrm{SID}},
\label{eq:adapt_objective}
\end{equation}
where $\mathcal{L}_{\mathrm{item}}=-\log p_{\mathrm{HAT}}(i^+\mid h)$ and $\mathcal{L}_{\mathrm{SID}}=-\log q(c(i^+)\mid h)$. Specifically, $\mathcal{L}_{\mathrm{item}}$ supervises the tilted item distribution from Equation~\ref{eq:hat_tilt}, jointly updating the branches, user gate, and historical correction using only next-item labels without intent annotations or teacher trajectories. Alongside it, $\mathcal{L}_{\mathrm{SID}}$ directly supervises JUMP's pre-tilt joint SID likelihood so that the mixture branches accurately model the target code distribution. At inference, FlashJUMP computes the exact HAT-adjusted score for every item in the catalog.

\section{Experiments}

We conduct comprehensive experiments on six benchmarks to evaluate the effectiveness and efficiency of SwiftDiff.

\begin{table*}[t]
\begingroup
\newcommand{\ms}[2]{\begin{tabular}[c]{@{}c@{}}\rule{0pt}{9.5pt}\textbf{#1}\\[-2.0pt]{\color{black!55}\fontsize{5.2}{6}\selectfont $\pm$#2}\rule[-2.5pt]{0pt}{0pt}\end{tabular}}
\newcommand{\imp}[1]{\textcolor{swteal}{\fontsize{7.0}{7.5}\selectfont +#1\%}}
\caption{\textbf{Next-item recommendation on Amazon Reviews 2023.} Notation and statistical significance follow Table~\ref{tab:amazon2014}.}\label{tab:amazon2023}
\centering\footnotesize
\renewcommand{\arraystretch}{1.00}
\setlength{\tabcolsep}{1.5pt}
\begin{tabularx}{\textwidth}{@{}>{\hspace{2pt}}l>{\hspace{5pt}\centering\arraybackslash}X*{3}{>{\centering\arraybackslash}X}p{5pt}*{4}{>{\centering\arraybackslash}X}p{5pt}*{4}{>{\centering\arraybackslash}X}@{}}
\toprule
& \multicolumn{4}{c}{\textbf{Industrial and Scientific}} && \multicolumn{4}{c}{\textbf{Musical Instruments}} && \multicolumn{4}{c}{\textbf{Video Games}}\\
\cmidrule(lr){2-5}\cmidrule(lr){7-10}\cmidrule(l){12-15}
Model & R@5 & N@5 & R@10 & N@10 && R@5 & N@5 & R@10 & N@10 && R@5 & N@5 & R@10 & N@10\\
\midrule
SASRec & 0.0240 & 0.0152 & 0.0379 & 0.0197 && 0.0331 & 0.0211 & 0.0525 & 0.0273 && 0.0516 & 0.0323 & 0.0823 & 0.0421\\
TIGER & 0.0282 & 0.0183 & 0.0446 & 0.0236 && 0.0359 & 0.0233 & 0.0566 & 0.0300 && 0.0529 & 0.0348 & 0.0823 & 0.0442\\
DiffuRec & 0.0190 & 0.0119 & 0.0310 & 0.0158 && 0.0283 & 0.0179 & 0.0465 & 0.0237 && 0.0425 & 0.0268 & 0.0709 & 0.0359\\
LETTER & 0.0273 & 0.0179 & 0.0423 & 0.0227 && 0.0362 & 0.0239 & 0.0562 & 0.0303 && 0.0552 & 0.0362 & 0.0863 & 0.0462\\
LC-Rec & 0.0280 & 0.0186 & 0.0434 & 0.0235 && 0.0379 & 0.0251 & 0.0587 & 0.0318 && 0.0567 & 0.0366 & 0.0891 & 0.0471\\
ActionPiece & 0.0284 & 0.0182 & 0.0452 & 0.0236 && 0.0383 & 0.0243 & 0.0615 & 0.0318 && 0.0591 & 0.0382 & 0.0927 & 0.0490\\
RPG & 0.0257 & 0.0174 & 0.0395 & 0.0218 && 0.0362 & 0.0241 & 0.0545 & 0.0300 && 0.0579 & 0.0397 & 0.0853 & 0.0485\\
LLaDA-Rec & 0.0310 & 0.0203 & 0.0474 & 0.0256 && 0.0406 & 0.0268 & 0.0623 & 0.0337 && 0.0623 & 0.0415 & 0.0942 & 0.0517\\
DiffGRM & 0.0279 & 0.0189 & 0.0441 & 0.0232 && 0.0382 & 0.0255 & 0.0593 & 0.0316 && 0.0602 & 0.0401 & 0.0925 & 0.0483\\
ANR-DiffRec & \underline{0.0327} & \underline{0.0226} & \underline{0.0494} & \underline{0.0279} && \underline{0.0410} & \underline{0.0273} & 0.0629 & \underline{0.0343} && \underline{0.0653} & \underline{0.0434} & \underline{0.0987} & \underline{0.0542}\\
JevRec & 0.0312 & 0.0198 & 0.0486 & 0.0253 && 0.0407 & 0.0263 & \underline{0.0643} & 0.0340 && 0.0621 & 0.0405 & 0.0966 & 0.0514\\
\specialrule{\lightrulewidth}{0.55ex}{0pt}
\rowcolor{swteal!10}
\textbf{SwiftDiff} & \ms{0.0366}{0.0006} & \ms{0.0245}{0.0002} & \ms{0.0537}{0.0001} & \ms{0.0300}{0.0001} && \ms{0.0467}{0.0005} & \ms{0.0311}{0.0002} & \ms{0.0699}{0.0006} & \ms{0.0386}{0.0002} && \ms{0.0723}{0.0003} & \ms{0.0485}{0.0001} & \ms{0.1074}{0.0005} & \ms{0.0597}{0.0001}\\
\rowcolor{gray!8}
\rule[-3.2pt]{0pt}{10.5pt}\quad\emph{Improv.} & \imp{11.8} & \imp{8.5} & \imp{8.6} & \imp{7.6} && \imp{14.0} & \imp{14.1} & \imp{8.7} & \imp{12.5} && \imp{10.7} & \imp{11.7} & \imp{8.8} & \imp{10.1}\\
\specialrule{\heavyrulewidth}{0pt}{0pt}
\end{tabularx}
\endgroup
\vspace{-6pt}
\end{table*}

\begin{table}[t]
\caption{\textbf{Quality and single-request latency on Beauty.} Latency is measured in milliseconds at batch size one.}
\label{tab:jump}
\centering\footnotesize
\setlength{\tabcolsep}{4pt}
\begin{tabularx}{\columnwidth}{l*{3}{>{\raggedleft\arraybackslash}X}}
\toprule
Model & R@10 & N@10 & Latency (ms)\\
\midrule
LLaDA-Rec & 0.0710 & 0.0418 & 20.02\\
\rowcolor{black!6}\quad + JUMP & 0.0757 & 0.0447 & \textbf{0.37}\\
\addlinespace[3pt]
DiffuRec & 0.0679 & 0.0414 & 121.61\\
\rowcolor{black!6}\quad + JUMP & 0.0681 & 0.0414 & \textbf{0.87}\\
\addlinespace[3pt]
DiffGRM & 0.0876 & 0.0502 & 17.60\\
\rowcolor{black!6}\quad + JUMP & 0.0885 & 0.0504 & \textbf{0.77}\\
\bottomrule
\end{tabularx}
\vspace{-8pt}
\end{table}

\subsection{Experimental Setup}\label{sec:setup}
\paragraph{Datasets \& Baselines.}
We evaluate SwiftDiff on six Amazon benchmarks: Beauty, Sports, and Toys from Amazon Reviews 2014, and Industrial, Instruments, and Games from Amazon Reviews 2023.
Following established protocols~\cite{rajput2023,shi2026},
we compare with representative sequential and generative recommenders. Sequential baselines include SASRec \citep{sasrec2018}, HSTU \citep{zhai2024}, and VQ-Rec \citep{vqrec}. Generative baselines include TIGER \citep{rajput2023}, LETTER \citep{letter}, LC-Rec \citep{lcrec}, RPG \citep{hou2025}, BARGE \citep{zeng2026}, ActionPiece \citep{actionpiece2025}, FLASH \citep{flash2026}, and AST-V2 \citep{ast2026}, as well as diffusion-based methods DiffuRec \citep{diffurec}, DiffGRM \citep{liu2026}, LLaDA-Rec \citep{shi2026}, ANR-DiffRec \citep{anr2026}, and JevRec \citep{jevrec2026}.
All baselines are reproduced under the same data splits and evaluation protocol from official implementations, and consistent with those reported in the original papers.

\paragraph{Metrics \& Implementation Details.}
We adopt leave-one-out evaluation: each user's last interaction is reserved for testing, the penultimate interaction for validation, and the remaining interactions for training. We report Recall@$K$ and NDCG@$K$ for $K\in\{5,10\}$ by ranking all items, with standard deviations over three random seeds for SwiftDiff.
We implement SwiftDiff in PyTorch on NVIDIA A100 GPUs and pretrain its four-layer, 256-dimensional backbone for up to 150 epochs using AdamW (learning rate $10^{-3}$, batch size 256, weight decay $0.05$), with 10 warm-up epochs followed by cosine decay.
For unified single-pass adaptation, we propose jointly fine-tuning the backbone,
JUMP, and HAT for up to 30 epochs with batch size 128 and $N=32$,
using respective learning rates of $5\times10^{-5}$, $10^{-4}$, and $10^{-2}$; the auxiliary SID loss weight is $\lambda_{\mathrm{SID}}=0.1$.

\subsection{Overall Performance}\label{sec:main}
Tables~\ref{tab:amazon2014} and~\ref{tab:amazon2023} show that SwiftDiff achieves the best results across all six datasets and four metrics, outperforming both autoregressive and diffusion recommenders. The gains extend beyond recall: NDCG@10 improves by 12.51\% on Instruments and 10.11\% on Games over the strongest baseline, indicating more accurate ranking near the top of the recommendation list. DiffGRM reports SID-level metrics with non-unique codes \citep{liu2026}; for SwiftDiff and other methods with one-to-one item codes, SID-level and item-level evaluation coincide. Crucially, SwiftDiff obtains these gains with a single backbone pass, without iterative denoising or beam search. This supports our central premise that accurate recommendation depends on preserving joint code dependence, rather than the serial trajectory used to recover it. JUMP represents multiple history-conditioned modes in parallel, while HAT adjusts their resulting item scores using learned historical preferences. Together, these designs enable one-pass joint prediction to improve recommendation quality while removing serial decoding.

\subsection{Generality and Efficiency of JUMP}\label{sec:transfers}\label{sec:efficiency}

\begin{figure}[t]
\centering
\includegraphics[width=0.96\columnwidth]{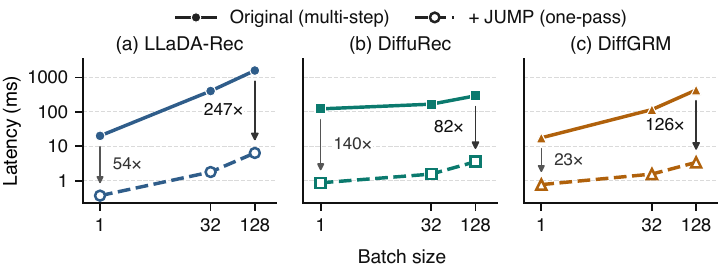}
\caption{\textbf{Batch scaling across three diffusion backbones.} Both axes are logarithmic.}
\label{fig:latency}
\vspace{-6pt}
\end{figure}

\paragraph{Cross-backbone transfer.}
When JUMP is used as a plug-and-play decoder across discrete (LLaDA-Rec, DiffGRM) and continuous (DiffuRec) diffusion backbones (Section~\ref{sec:jump}, Table~\ref{tab:jump}), one-pass mixture prediction maintains or improves accuracy while cutting single-request latency by 23--140$\times$. Under batching (Figure~\ref{fig:latency}), avoiding serial beam-search overhead widens speedups to 82--247$\times$ at batch size~128 (at most 6.4\,ms). On the full 57,439-user Instruments test set across four A100 GPUs, SwiftDiff finishes inference in 1.15\,s, versus 196.8\,s for LLaDA-Rec and 48.3\,s for DiffGRM.

\paragraph{Parameter efficiency.}
To verify that these gains do not stem from parameter count, we compare model size, accuracy, and single-request latency on Industrial (Table~\ref{tab:params}). SwiftDiff uses fewer parameters than autoregressive baselines such as TIGER and BARGE while delivering the highest accuracy at sub-millisecond latency (over 100$\times$ faster than TIGER and BARGE, and 3.5$\times$ faster than SASRec). In contrast, scaling LLaDA-Rec to a comparable parameter budget lowers accuracy and increases latency, confirming that SwiftDiff's advantage comes from one-pass joint decoding rather than larger model capacity. Moreover, the compact 16-branch variant matches the 32-branch model at lower latency, giving a strong size--speed trade-off.

\begin{table}[t]
\caption{\textbf{Model size, accuracy, and latency on Industrial.} TIGER/BARGE sizes follow \citet{zeng2026}; batch-one latency.}\label{tab:params}
\centering\footnotesize
\setlength{\tabcolsep}{3pt}
\begin{tabular*}{\columnwidth}{@{}l@{\extracolsep{\fill}}rrrr@{}}
\toprule
Model & Params & R@10 & N@10 & Latency (ms)\\
\midrule
SASRec & 3.7M & 0.0379 & 0.0197 & 1.22 \\
TIGER & 22.7M & 0.0446 & 0.0236 & 38.51 \\
BARGE & 19.9M & 0.0491 & 0.0276 & 40.77\\
LLaDA-Rec & 4.7M & 0.0474 & 0.0256 & 20.02\\
LLaDA-Rec (scaled) & 13.2M & 0.0430 & 0.0224 & 25.68\\
\midrule
SwiftDiff ($N=16$) & 9.2M & \textbf{0.0539} & \textbf{0.0301} & \textbf{0.33}\\
SwiftDiff ($N=32$) & 13.4M & 0.0537 & 0.0300 & 0.35\\
\bottomrule
\end{tabular*}
\vspace{-10pt}
\end{table}

\begin{figure}[t]
\centering
\includegraphics[width=0.9\columnwidth]{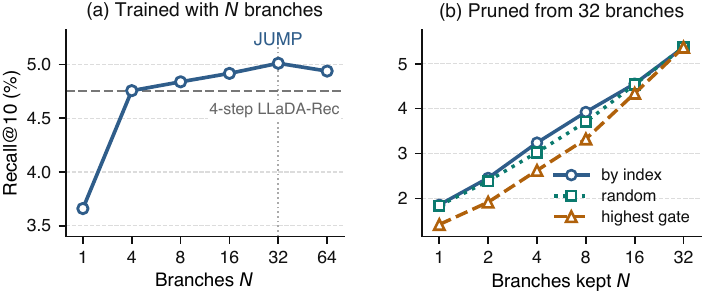}
\vspace{-6pt}
\caption{\textbf{Effect of width $N$ on Recall@10 (Industrial).} (a) JUMP heads trained with $N$ branches on LLaDA-Rec. (b) Branches retained from 32-branch SwiftDiff.}
\label{fig:width}
\vspace{-8pt}
\end{figure}

\subsection{Ablation}\label{sec:width}

\paragraph{Number of branches.}
Figure~\ref{fig:width} varies the number of branches $N$ on Industrial in two ways. In panel~(a) we train JUMP heads with $N$ branches on the LLaDA-Rec backbone. A single branch, which predicts the four code coordinates independently, falls 23\% below the original four-step decoder in Recall@10. Four branches already match the decoder, Recall@10 peaks at 32 branches at 5.4\% above it, and 64 branches bring no further gain. NDCG@10 behaves the same way.
In panel~(b) we keep $N$ of the 32 branches of the trained SwiftDiff model and renormalize the gate over the retained set. Recall@10 drops monotonically as branches are removed, whether they are kept by index, at random or by gate weight. Keeping the highest-weight branches is the worst rule, so no small subset carries the ranking on its own. NDCG@10 follows the same trend. The dependence among code coordinates is therefore supplied by width: one pass with enough branches recovers, and exceeds, what the multi-step decoder obtains through depth. The branches are complementary rather than redundant: two branches share only two of their top-ten items on average, and at an equal candidate budget the mixture retrieves more targets than the union of branch lists (Appendix~\ref{app:jumpchecks}).

\paragraph{Component ablation.}

Table~\ref{tab:ablation} compares component variants to show how they contribute to the performance.
With $N=1$, JUMP reduces to a single product distribution over SID positions and achieves 0.0492 Recall@10 and 0.0269 NDCG@10. It already exceeds the four-step LLaDA-Rec decoder, while the full 32-branch model improves both metrics further.
The \textit{item-softmax} baseline learns an item-specific output layer on the same backbone setting, replacing the JUMP head.
It achieves 0.0450 Recall@10 and 0.0254 NDCG@10, while SwiftDiff with JUMP improves over it by 19.3\% and 18.4\%, respectively, supporting the effectiveness of joint SID modeling.
Removing HAT lowers Recall@10 by 4.1\% and NDCG@10 by 7.3\% at no change in latency, and replacing the spherical orthogonal codes lowers them by a further 1.7\% and 2.0\%.
FlashJUMP leaves both metrics unchanged and cuts latency from 4.28 to 0.35\,ms, a 12.2$\times$ speedup.
The one-pass structure alone is already 4.7$\times$ faster than the four-step decoder, and together with FlashJUMP it is 57$\times$ faster.

\begin{table}[H]
\caption{\textbf{Component ablation on Industrial.} We report component variants and a direct item-softmax comparison against the full 32-branch model.
Latency is measured at batch size one.}\label{tab:ablation}
\centering\small
\begin{tabular*}{0.95\columnwidth}{@{}l@{\extracolsep{\fill}}rrr@{}}
\toprule
Variant & R@10 & N@10 & Latency(ms)\\
\midrule
SwiftDiff & 0.0537 & 0.0300 & 0.35 \\
\midrule
w/o HAT & 0.0515 &0.0278 & 0.35 \\
branch $N=1$  & 0.0492 & 0.0269 & 0.32\\
item-softmax & 0.0450 & 0.0254 & 0.32\\
w/o spherical code  & 0.0528 & 0.0294 &  0.35\\
w/o FlashJUMP & 0.0537 & 0.0300 & 4.28 \\
\midrule
LLaDA-Rec base & 0.0474 & 0.0256 & 20.02 \\
\bottomrule
\end{tabular*}
\vspace{-0.3cm}
\end{table}

\begin{figure}[t]
\centering
\includegraphics[width=0.92\columnwidth]{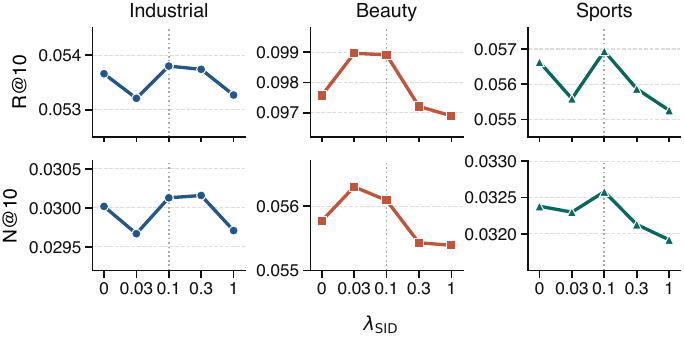}
\vspace{-8pt}
\caption{\textbf{Sensitivity to $\lambda_{\mathrm{SID}}$ across three datasets.} Top: Recall@10; bottom: NDCG@10. Dashed lines mark $\lambda_{\mathrm{SID}}=0.1$.}\label{fig:hp}\vspace{-12pt}
\end{figure}

\paragraph{Impact of $\lambda_{\mathrm{SID}}$.}
Figure~\ref{fig:hp} varies the weight $\lambda_{\mathrm{SID}}$ in Equation~\ref{eq:adapt_objective} of the SID-level objective.
Across Industrial, Beauty and Sports,
both Recall@10 and NDCG@10 remain stable across all tested values (within 3\%), showing that moderate code-level supervision regularizes branch distributions without hindering item-level ranking. We adopt $\lambda_{\mathrm{SID}}=0.1$ as the most consistent choice across datasets.

\section{Conclusion}
We propose that the serial depth of diffusion recommenders is not required to express the joint dependence among the tokens of a complete code. JUMP carries this dependence through parallel width: a shared latent mode couples the positions, the covariance across branches restores what independent prediction loses, and ranking a top-$k$ list requires far less width than representing the full distribution. Together with spherical orthogonal codes, FlashJUMP and History-Aware Tilting, SwiftDiff ranks first on all six benchmarks and, as a drop-in decoder, speeds up three diffusion backbones by 23--140$\times$ while matching or improving their accuracy. Replacing depth by width offers a general route to fast generative retrieval over finite item sets.
\label{main:end}

\section*{Impact Statement}
This work advances generative recommendation by replacing multi-round diffusion decoding with one-pass parallel mixture prediction, lowering serving latency and compute costs while improving ranking accuracy.

At the same time, faster and stronger personalization can amplify existing risks: detailed history modeling may raise user privacy concerns; stronger top-$k$ personalization and repeat-sensitive tilting may reinforce filter bubbles or exposure bias; and fixed semantic item codes may disadvantage underrepresented or newly arriving items if embeddings are biased or updated infrequently.

Mitigations include strict data retention and user-consent policies with access control, regular fairness and diversity audits across items and users, and periodic codebook updates under domain oversight.

\section*{AI Disclosure Statement}
Generative AI assisted with experiment implementation, analysis of experiment records, mathematical exposition, and drafting.

\bibliography{references}
\bibliographystyle{icml2027}
\clearpage
\appendix
\providecommand{\apptocsec}[3]{\noindent\makebox[2em][l]{\textbf{#1}}\textbf{#2}\dotfill\textbf{\pageref{#3}}\par\vspace{2pt}}
\providecommand{\apptocsub}[3]{\noindent\hspace*{2em}\makebox[2.6em][l]{#1}#2\dotfill\pageref{#3}\par\vspace{1pt}}

\providecommand{\apptocsec}[3]{\par\vspace{4pt}\noindent\makebox[2.4em][l]{\textbf{#1}}\textbf{#2}\dotfill\textbf{\pageref{#3}}\par\vspace{7pt}}
\providecommand{\apptocsub}[3]{\noindent\hspace*{2.4em}\makebox[3.1em][l]{#1}#2\dotfill\pageref{#3}\par\vspace{5.5pt}}

\twocolumn[
\begin{center}{\Large\bfseries Appendix}\end{center}
\vspace{26pt}
{\large
\apptocsec{A}{Experimental Details}{app:details}
\apptocsub{A.1}{Datasets and Evaluation Protocol}{app:data}
\apptocsub{A.2}{Item Codes}{app:codes}
\apptocsub{A.3}{Training and Plug-in Study}{app:training}
\apptocsub{A.4}{History-Aware Tilting}{app:hat}
\vspace{14pt}
\apptocsec{B}{Theoretical Analysis}{app:derivations}
\apptocsub{B.1}{Proofs of Propositions 1 and 2}{app:proofs12}
\apptocsub{B.2}{Ranking Width (Proposition 3)}{app:rankwidth}
\apptocsub{B.3}{Width of a Fitted Head (Propositions 4 and 5)}{app:fitted}
\apptocsub{B.4}{Gradients and Branch Assignment}{app:grad}
\apptocsub{B.5}{Comparing Rankings and Preserving the Retrieval Boundary}{app:compare}
\apptocsub{B.6}{Geometric Interpretation}{app:geometry}
\apptocsub{B.7}{Gaussian Calibration of the Gate}{app:gaussian}
\vspace{14pt}
\apptocsec{C}{Additional Experimental Results}{app:jumpchecks}
\apptocsub{C.1}{Model Size and Latency}{app:params}
\apptocsub{C.2}{Exactness of the Optimized Path}{app:exact}
\apptocsub{C.3}{Branch Analysis}{app:branches}
\apptocsub{C.4}{Long Histories and Computational Cost}{app:cost}
\apptocsub{C.5}{Code Collisions and Evaluation Granularity}{app:collision}
\apptocsub{C.6}{Collaborative Enhancement}{app:collaborative}
\vspace{14pt}
\apptocsec{D}{Limitations and Future Work}{app:limitations}
}
]
\thispagestyle{plain}
\clearpage

\section{Experimental Details}\label{app:details}

\subsection{Datasets and Evaluation Protocol}\label{app:data}

Every dataset uses leave-one-out next-item prediction. For each user the last
interaction is the test target, the penultimate one is used for model selection,
and all earlier interactions form the history. Recall@$K$ and NDCG@$K$ are
computed by ranking all items, without removing items that occur in the
history. A model is selected by validation NDCG@10 and reported once on test.
SwiftDiff entries are means and standard deviations over three seeds.

Table~\ref{tab:datasets} summarizes the six benchmarks after preprocessing. The three Amazon Reviews 2014 categories follow the splits of \citet{rajput2023} and \citet{liu2026}, and the three Amazon Reviews 2023 categories follow \citet{shi2026}.

\begin{table}[H]
\centering\small
\caption{\textbf{Dataset statistics.} Avg.\ len is the average number of interactions per input sequence.}\label{tab:datasets}
\begin{tabular*}{\columnwidth}{@{}l@{\extracolsep{\fill}}rrrrr@{}}
\toprule
Dataset & \#Users & \#Items & \#Inter. & Sparsity & Avg.\ len\\
\midrule
Beauty & 22,363 & 12,101 & 176,139 & 99.935\% & 8.87\\
Sports & 35,598 & 18,357 & 260,739 & 99.960\% & 8.32\\
Toys & 19,412 & 11,924 & 148,185 & 99.936\% & 8.63\\
\midrule
Industrial & 50,985 & 25,848 & 412,947 & 99.969\% & 8.10\\
Instruments & 57,439 & 24,587 & 511,836 & 99.964\% & 8.91\\
Games & 94,762 & 25,612 & 814,586 & 99.966\% & 8.60\\
\bottomrule
\end{tabular*}
\end{table}

\subsection{Item Codes}\label{app:codes}

We project 768-dimensional item text embeddings to 512 dimensions, whiten
them, and normalize them to unit length. We then apply an orthogonal
product-quantization rotation and split each vector into four 128-dimensional
blocks. Each block is normalized and assigned to one of 256 spherical
centroids. Unlike residual quantization in RQ-VAE~\citep{rajput2023},
this step does not depend on earlier code assignments.

As different items can receive the same SID under blockwise quantization~\citep{liu2026,cai2026sprint},
we use a final joint assignment to ensure that $c(i)=c(a)$ if and only if
$i=a$. In HAT (Section~\ref{sec:hat}), a full SID match therefore identifies
the same item, while partial matches allow related items to share historical
evidence.

\subsection{Training and Plug-in Study}\label{app:training}

Training uses the two-stage procedure of Section~\ref{sec:objective}. The
backbone is first pretrained with its denoising objective; the backbone, JUMP
and HAT are then adapted jointly with $\mathcal L_{\rm adapt}$ in
Equation~\ref{eq:adapt_objective}, with all target positions masked and the
observed next item as the only label.

Tables~\ref{tab:amazon2014} and~\ref{tab:amazon2023} report SwiftDiff on
all six datasets. Table~\ref{tab:jump} isolates the decoder: for each published
backbone we keep its checkpoint, split, history length and tokenizer, replace
only the decoder by the joint head, and refit that head with the same next-item
objective. LLaDA-Rec is evaluated at item level with 20-item histories, DiffuRec with 50-item histories and 32 reverse steps, and DiffGRM on Beauty with OPQ4 codes and SID-level evaluation over its legal codes.

\subsection{History-Aware Tilting}\label{app:hat}

The repeat term uses the centered code-match kernel
\begin{equation}
\begin{aligned}
 \kappa(i,i_t)&=\prod_{j=1}^{D}\big[1-\sigma_j+\sigma_j\,\mathbf 1\{c_j(i)=c_j(i_t)\}\big]\\
 &\quad -\prod_{j=1}^{D}(1-\sigma_j),\qquad 0.98\le\sigma_j<1,
 \end{aligned}
\end{equation}
which is zero for a candidate with no matching token and largest for an exact repeat, and $r_{\rm hist}(i,h)=\sum_tw_t(h)\,k(i,i_t)$ with a signed weight $w_t(h)$ predicted from the user context. The recent-preference term pools the last ten item vectors $v_t$,
\begin{align}
 a_t&=\operatorname{softmax}_t\big(w^\top v_t+b_t+\gamma\cos(v_t,v_{\rm last})\big),\nonumber\\
 r_{\rm recent}(i,h)&=\frac{(W\textstyle\sum_ta_tv_t)^\top v_i}{\sqrt d}+b_i,
\end{align}
and analogous terms $r_{\rm older}$ and $r_{\rm extra}$ summarize earlier history and additional directions. The item score is $u(h,i)=r_{\rm hist}+r_{\rm recent}+r_{\rm older}+r_{\rm extra}$, and the ranker scores $q(c(i)\mid h)\exp u(h,i)$.

\section{Theoretical Analysis}\label{app:derivations}

\subsection{Proofs of Propositions 1 and 2}\label{app:proofs12}

Proposition~1 follows by adding and subtracting $\sum_j\mathbb E_P\log P_j(c_j)$ in the divergence. For Proposition~2, write $u_m=\prod_{j\in A}p_{mj}(c_j)$ and $v_m=\prod_{j\in B}p_{mj}(c_j)$ for a split $(A,B)$; then $Q_{A,B}=\sum_m\pi_mu_mv_m^\top$, a sum of $N$ rank-one matrices. Giving each positive-probability prefix its own branch, with point masses on the prefix tokens, the conditional law of the last token and gate weight equal to the prefix probability, represents any $P$. When $P$ is supported on $r$ codes with pairwise distinct prefixes and suffixes, the flattening is a diagonal block of rank $r$, and one point-mass branch per code attains the bound in the closure of the model.

\subsection{Ranking Width}\label{app:rankwidth}
Proposition~2 bounds the width needed to represent a code distribution exactly.
Ranking asks for less: only the order of the leading items must be correct.

\textbf{Proposition 3 (Ranking width).}
Let $c_1,\dots,c_k$ be distinct codes. There is a JUMP head with $N=k$ branches
for which
\begin{equation}
\begin{gathered}
q(c_1)>q(c_2)>\dots>q(c_k)>q(c),\\
\forall c\notin\{c_1,\dots,c_k\}.
\end{gathered}
\label{eq:rankwidth}
\end{equation}
Hence preserving any top-$k$ list requires at most $k$ branches, independently
of the codebook sizes $|\mathcal V_j|$ and of the number of positions $D$.

\textit{Proof.} Fix $\epsilon\in(0,1)$ and give branch $m$ the distributions
$p_{mj}=(1-\epsilon)\,\delta_{c_{m,j}}+\epsilon\,u_j$, where $\delta_{c_{m,j}}$
is the point mass on the $j$-th token of $c_m$ and $u_j$ is uniform on
$\mathcal V_j$. Set the gate to $\pi_m\propto1/m$. Branch $m$ assigns
$\prod_j\big(1-\epsilon+\epsilon/|\mathcal V_j|\big)\to1$ to $c_m$ and at most
$\epsilon$ to any other code, so
$q(c_m)=\pi_m+O(\epsilon)$ while every code outside the list receives $O(\epsilon)$.
Since the gate weights are strictly decreasing and positive, a small enough
$\epsilon$ yields Equation~\ref{eq:rankwidth}, with every branch distribution
strictly positive. $\square$

Propositions~2 and~3 separate two requirements. An exact fit can need width of
the order of the rank of the code flattenings, which for generic distributions
grows with the codebook size, whereas a top-$k$ list never needs more than $k$
branches. The width of JUMP is therefore set by the ranking cutoff rather than
by the codebook, which is why a moderate $N$ suffices in practice
(Figure~\ref{fig:width}). Propositions~4 and~5 below turn this capacity
statement into a test that can be applied to a fitted head.

\subsection{Width of a Fitted Head}\label{app:fitted}

For a positive next item $i^+$, define the branch energy $e_m(i^+,h)=-\sum_j\log p_{mj}(c_j(i^+)\mid h)$ and the share of its probability contributed by branch $m$,
\begin{equation}
 r_m(i^+,h)=\frac{\pi_m(h)\exp[-e_m(i^+,h)]}{q(c(i^+)\mid h)}.
 \label{eq:resp}
\end{equation}
The gate is common to all candidates of a user, whereas the responsibilities depend on the candidate.

For an already fitted head there is a more direct width criterion on the candidate items. Fix a history, and retain a nonempty subset $S$ of its branches. Renormalize their weights and leave their token probabilities fixed. Write $\pi(S)=\sum_{m\in S}\pi_m$ and $R_i(S)=\sum_{m\in S}r_m(i,h)$, the share of item $i$'s probability supplied by the retained branches. Then
\begin{equation}
 q_S(c(i)\mid h)=q(c(i)\mid h)\frac{R_i(S)}{\pi(S)}.
 \label{eq:retain}
\end{equation}
The identity follows by substituting Equation~\ref{eq:resp} into the partial sum over $S$. The denominator is common to all items. Thus the ranking effect of removing a branch depends on which items rely on it. Its gate weight alone cannot determine whether removing it changes the list.

More precisely, let $A$ be the unique top-$k$ set of the full head, and let $s_i$ denote its score, including any fixed additive history term. \textbf{Proposition 4 (Retained width).} The restricted head preserves $A$ with a strict boundary if and only if, for every $i\in A$ and $j\notin A$,
\begin{equation}
  s_i-s_j>\log R_j(S)-\log R_i(S).
  \label{eq:subsetmargin}
\end{equation}
Taking logs in Equation~\ref{eq:retain} and subtracting the two new scores proves both directions. For example, if two items each retain half their probability, their score difference is unchanged. If the higher-ranked item retains half and its competitor retains all of its probability, the former needs a margin greater than $\log 2$ to stay ahead. A simpler sufficient condition uses only the original cutoff gap $\gamma=s_{(k)}-s_{(k+1)}$: $\min_{i\in A}R_i(S)>\exp(-\gamma)$ suffices because $R_j(S)\le 1$ for every competitor. These conditions test compression of a fitted mixture. Independently training a four-branch head can change the component distributions themselves.

Let $A$ be the top-$k$ set returned by a reference decoder, write $f_m(i)=\prod_jp_{mj}(c_j(i)\mid h)$, and let $u_i$ be the fixed history score. For $i\in A$ and $j\notin A$, branch $m$ contributes signed evidence
\begin{equation}
 a_m^{ij}=\pi_m\big(e^{u_i}f_m(i)-e^{u_j}f_m(j)\big),
 \label{eq:signedbranch}
\end{equation}
and for a subset $S$ we write $U_{ij}(S)=\sum_{m\in S}[a_m^{ij}]_+$ and $V_{ij}(S)=\sum_{m\in S}[-a_m^{ij}]_+$.

\textbf{Proposition 5 (Robust retained width).}
Let $\epsilon\ge0$. A nonempty subset $S$ returns exactly $A$ with a strict cutoff under every gate adjustment $\pi_m\mapsto\pi_me^{\delta_m}$ with $\max_{m\in S}\delta_m-\min_{m\in S}\delta_m\le\epsilon$ if and only if
\begin{equation}
 U_{ij}(S)>e^\epsilon V_{ij}(S)\quad\text{for every }i\in A,\ j\notin A.
 \label{eq:robustwidth}
\end{equation}
The smallest such $|S|$ is the retained width for that history. The criterion depends on which items rely on each branch rather than on the gate weights, so removing a high-weight branch can change the list while removing a low-weight one may not.

\textit{Proof of Proposition~5.} The sign of each adjusted score difference is the sign of $\sum_{m\in S}e^{\delta_m}a_m^{ij}$, since exponentiation preserves order and the gate normalizer is positive and common to both items. Subtracting a common log weight leaves the sign unchanged. We may therefore vary the multipliers in $[1,e^\epsilon]$. The minimum signed sum assigns $1$ to favorable branches and $e^\epsilon$ to opposing branches, giving $U_{ij}-e^\epsilon V_{ij}$. A single crossing pair attaining zero already destroys strict separation. $\square$

\subsection{Gradients and Branch Assignment}\label{app:grad}

For the code loss $\ell_{\rm code}=-\log q(c(i^+)\mid h)$, write $a_m$ for the
gate logits and $b_{mjv}$ for the token logits entering the softmaxes.
Differentiation gives
\begin{align}
 \partial_{a_m}\ell_{\rm code}&=\pi_m-r_m,\nonumber\\
 \partial_{b_{mjv}}\ell_{\rm code}
 &=r_m\big[p_{mj}(v\mid h)-\mathbf 1\{v=c_j(i^+)\}\big].
 \label{eq:grad}
\end{align}
Every position in a branch receives the same item-specific weight $r_m$, so a
branch learns most from items whose tokens it can explain jointly. The label is
the observed item, and fitting the head therefore requires neither latent branch
annotations nor trajectories sampled from the original decoder.

The full-item denominator changes what the branches learn from an interaction. Let
$Q_{\mathcal E}(i\mid h)$ be the softmax of $s_i$ over eligible entries.
Differentiating the item-level loss $\mathcal L_{\rm item}$ in Equation~\ref{eq:adapt_objective} with respect to a gate logit gives
\begin{equation}
 \partial_{a_m}\ell_{\rm cat}
   =\sum_{i\in\mathcal E}Q_{\mathcal E}(i\mid h)r_m(i,h)
      -r_m(i^+,h).\label{eq:catgrad}
\end{equation}
Indeed, $\partial_{a_m}s_i=r_m(i,h)-\pi_m(h)$, and the two occurrences of $\pi_m$
cancel. A branch gains weight when its share of the observed item's score exceeds
its average share across likely competitors, so a branch that explains a common
token equally well for the positive and for the competitors receives little
preference from this update. Equations~\ref{eq:grad} and~\ref{eq:catgrad} give
complementary reasons for learning the code and full-item objectives from the same
label.

The code loss $\ell_{\rm code}=-\log q(c(i^+)\mid h)$ admits a variational form. For any categorical distribution $w$ over branches, substituting Equation~\ref{eq:resp} into $D_{\rm KL}(w\|r)$ yields
\begin{equation}
 \ell_{\rm code}=\min_{w\in\Delta_N}
 \left[\sum_m w_m e_m(i^+,h)+D_{\rm KL}(w\|\pi(h))\right].
 \label{eq:free}
\end{equation}
The minimizer is $r$. The first term favors branches that predict all of the item's tokens well. The second measures how far that explanation moves from the weights supplied by the history.

\subsection{Comparing Rankings and Preserving the Retrieval Boundary}\label{app:compare}

The same reasoning can compare predictions from two different models without treating either model's scores as ground truth. Let $A_\ell$ be the first $\ell$ entries of a serial decoder and $B_\ell$ the first $\ell$ of the joint decoder. With one next item drawn from the data law $P_h$, the difference in expected Recall@$k$ at this history is exactly
\begin{equation}
 \Delta_k(h)=P_h(B_k\setminus A_k)-P_h(A_k\setminus B_k).
 \label{eq:exchange}
\end{equation}
Items selected by both decoders cancel. This expresses why a joint head can improve recall while assigning very different probabilities to items far down the list. It also identifies an observable quantity: for paired histories and targets the two terms are the fractions of newly recovered and lost positives. Estimating a separate conditional distribution for every history is unnecessary for measuring their population difference.

For an ordered metric let $w_r=1/\log_2(r+1)$ for $r\le k$ and $w_{k+1}=0$. A positive at rank $r$ occurs in every prefix from $r$ to $k$. Its discount therefore equals $\sum_{\ell=r}^k(w_\ell-w_{\ell+1})$. Summing over positives gives the exact expected NDCG difference
\begin{equation}
 \Delta_{\rm NDCG}(h)=
 \sum_{\ell=1}^k (w_\ell-w_{\ell+1})\,\Delta_\ell(h).
 \label{eq:prefixexchange}
\end{equation}
A model can gain top-ten hits and lose discounted gain if it also moves enough targets out of the first few positions. For a reduced-width head, Equation~\ref{eq:subsetmargin} can be applied at each prefix. It describes the change in model scores; Equations~\ref{eq:exchange} and~\ref{eq:prefixexchange} describe the consequence for observed relevance. A head that preserves all ten prefix sets also preserves their order under a fixed tie rule.

Let $s_{(k)}$ and $s_{(k+1)}$ denote adjacent scores in descending order. If each
computed score differs from its reference by at most $\epsilon$, the top-$k$ set
is unchanged whenever $s_{(k)}-s_{(k+1)}>2\epsilon$: the difference between a
retained and an excluded item can shrink by at most $2\epsilon$. Preserving order
within the top $k$ requires the same argument for the corresponding adjacent gaps.
This separates two questions in the evaluation: whether the joint head ranks the
target highly, and whether a faster implementation preserves the ranking of that
fitted head.

\subsection{Geometric Interpretation}\label{app:geometry}

\begin{figure}[t]
\centering
\includegraphics[width=\columnwidth]{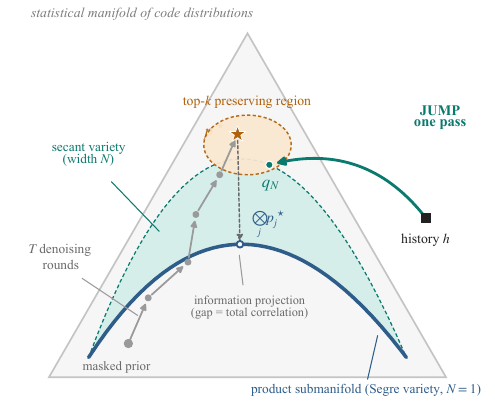}
\vspace{-6pt}
\caption{\textbf{One-pass joint decoding on the statistical manifold of code distributions.} Multi-round denoising follows a discretized trajectory (gray) from the masked prior to the terminal distribution $p^\star$, one backbone call per round. JUMP maps the history $h$ directly to $q_N$ in one pass (teal). An independent head is confined to the product submanifold (blue), whose closest point to $p^\star$ is the product of its marginals; the gap is the total correlation. Width $N$ enlarges the reachable set to the $N$-th secant variety (shaded), and ranking only requires reaching the top-$k$ preserving region (orange), not $p^\star$ itself.}
\label{fig:geometry}
\end{figure}

A one-pass head maps each history to a point on the statistical manifold of code
distributions, the probability simplex equipped with the Fisher metric
\citep{amari2016}. With $N=1$ the reachable set is the Segre variety of product
distributions, on which the positions are independent. With $N$ branches it is the
$N$-th secant variety, the mixtures of $N$ rank-one tensors \citep{landsberg2012},
which grows with $N$. Propositions~1--3 read directly in this picture
(Figure~\ref{fig:geometry}). The information projection of the terminal
distribution $p^\star$ onto the Segre variety is the product of its marginals, at
KL distance $\mathrm{TC}(p^\star)$, so independent prediction cannot get closer
however well it is trained. Reaching $p^\star$ exactly requires a secant order at
least the rank of its code flattenings. Ranking only requires entering the region
of distributions that keep the top-$k$ order on the item codes, which secant
order $k$ already reaches.

Multi-round denoising traces a discretized trajectory on the same manifold, from
the prior of the fully masked state to $p^\star$, at one backbone call per step.
Recall and NDCG depend only on the endpoint. Trajectory accelerators reduce the
number of steps but keep the path, so their quality is bounded by it; SwiftDiff
learns the map from the history to the endpoint directly. Scoring the endpoint is
a structured inner product: the log probabilities of branch $m$ form a user vector,
an item's code is a concatenation of one-hot vectors, and the $N$ inner products
are merged by log-sum-exp into a probability normalized over the item set.

In image and language generation the valid outputs cannot be enumerated, so
accelerators take the teacher's trajectory as the target. In recommendation every
valid output is the code of a known item, so the terminal distribution can be
evaluated on all of them in one pass. Table~\ref{tab:outputspace} contrasts the
output spaces of generative tasks, and Table~\ref{tab:paradigms} places SwiftDiff
among diffusion-based recommenders.

\begin{table*}[!t]
\centering\small
\setlength{\tabcolsep}{7pt}
\renewcommand{\arraystretch}{1.38}
\caption{\textbf{Diffusion models across generative tasks.} Image and language diffusion generate in spaces whose valid outputs cannot be enumerated, so their accelerators take the teacher's denoising trajectory as the target. In recommendation every valid output is the code of an item in a known, finite set, so the terminal distribution can be represented directly and every valid output scored exactly.}\label{tab:outputspace}
\begin{tabularx}{\textwidth}{@{}>{\raggedright\arraybackslash}p{0.2\textwidth}>{\raggedright\arraybackslash}X>{\raggedright\arraybackslash}X>{\columncolor{swteal!7}\raggedright\arraybackslash}X@{}}
\toprule
 & \textbf{Image diffusion} & \textbf{Language diffusion} & \textbf{\color{swteal}Diffusion recommendation}\\
\midrule
\rowcolor{black!5}\multicolumn{4}{@{\hspace{4pt}}l}{\textsc{What is generated}}\\
Generated object & pixels or image latents & a sequence of text tokens & the code of the next item\\
Forward corruption & Gaussian noise & masking or token substitution & Gaussian noise on embeddings, or masking of SID tokens\\
Dependence to preserve & among neighboring pixels and regions & among tokens of the sequence & among the $D$ tokens of one item code\\
\rowcolor{black!5}\multicolumn{4}{@{\hspace{4pt}}l}{\textsc{Output space}}\\
Size & continuous & vocabulary size to the power of the length & number of items ($\sim\!10^4$ here)\\
Valid outputs enumerable & no & no & \textbf{yes}, one code per item\\
Exact score of every valid output & infeasible & infeasible & \textbf{feasible} in a single pass\\
\rowcolor{black!5}\multicolumn{4}{@{\hspace{4pt}}l}{\textsc{Use and evaluation}}\\
What the user receives & one sample & one sample & a ranked top-$k$ list\\
Typical metric & sample quality & likelihood, sample quality & Recall@$k$, NDCG@$k$ over all items\\
\rowcolor{black!5}\multicolumn{4}{@{\hspace{4pt}}l}{\textsc{Inference cost and acceleration}}\\
Main cost driver & denoising steps & steps $\times$ sequence length & rounds $\times$ beam width\\
Typical number of steps & tens to a thousand & tens to thousands & 1{,}000 (DreamRec), 32 (DiffuRec), 4 (LLaDA-Rec)\\
Natural acceleration target & the teacher's trajectory & the teacher's trajectory & \textbf{the terminal distribution}\\
Representative accelerators & DDIM \citep{ddim}, progressive distillation \citep{progdistill}, consistency models \citep{consistency} & APD \citep{israel2025apd}, Di4C \citep{hayakawa2025} & TA-Rec \citep{mao2025tarec} shortens the trajectory; \textbf{JUMP bypasses it}\\
\bottomrule
\end{tabularx}
\end{table*}

\begin{table*}[!t]
\centering\small
\setlength{\tabcolsep}{7pt}
\renewcommand{\arraystretch}{1.38}
\caption{\textbf{Three paradigms of diffusion-based generative recommendation from a geometric view.} Continuous diffusion denoises a single point in the item embedding space; discrete SID diffusion follows a trajectory on the statistical manifold of code distributions; SwiftDiff maps the history directly to the endpoint of that trajectory.}\label{tab:paradigms}
\begin{tabularx}{\textwidth}{@{}>{\raggedright\arraybackslash}p{0.2\textwidth}>{\raggedright\arraybackslash}X>{\raggedright\arraybackslash}X>{\columncolor{swteal!7}\raggedright\arraybackslash}X@{}}
\toprule
 & \textbf{Continuous diffusion} & \textbf{Discrete SID diffusion} & \textbf{\color{swteal}SwiftDiff (ours)}\\[-2pt]
 & {\footnotesize\color{black!60}DreamRec, DiffuRec, TA-Rec} & {\footnotesize\color{black!60}LLaDA-Rec, DiffGRM} & {\footnotesize\color{black!60}JUMP + FlashJUMP}\\
\midrule
\rowcolor{black!5}\multicolumn{4}{@{\hspace{4pt}}l}{\textsc{Representation}}\\
Space & Euclidean item embedding space & statistical manifold of code distributions & statistical manifold of code distributions\\
Generated object & one target embedding & a sequence of SID tokens & parameters of a joint code distribution\\
Dependence among positions & not modeled (single vector) & conditioning across rounds, depth $T$ & \textbf{covariance across branches}, width $N$\\
\rowcolor{black!5}\multicolumn{4}{@{\hspace{4pt}}l}{\textsc{Inference}}\\
Generation process & denoising trajectory in the embedding space & discretized trajectory, one backbone call per round & \textbf{direct map} from the history to the endpoint\\
How the top-$k$ list is obtained & similarity between one point and every item & beam search over partial codes & \textbf{exact} joint scores of all candidate items\\
Backbone calls per request & tens to thousands & rounds $\times$ beam width & \textbf{one}\\
\rowcolor{black!5}\multicolumn{4}{@{\hspace{4pt}}l}{\textsc{Ranking behavior}}\\
Multiple interests & limited to one point & limited by the beam width & one branch per interest mode\\
Score semantics & unnormalized similarity & sequence probability within the beam & probability normalized over the item set\\
\bottomrule
\end{tabularx}
\end{table*}

\subsection{Gaussian Calibration of the Gate}\label{app:gaussian}

The categorical gate in Equation~\ref{eq:joint} can be calibrated while holding the branch distributions fixed. Assign each branch a point $z_m\in\mathbb R^d$. To derive the points, we collect each branch's coordinate probabilities on 2,048 training histories, take componentwise square roots, and center them across branches. The leading eight eigendirections of their branch-by-branch Gram matrix give the fixed coordinates, scaled by the square roots of their eigenvalues and normalized to unit root-mean-square magnitude. Branches with similar predictive distributions consequently receive similar coordinates.

A history predicts a mean $\mu_h$ and a positive diagonal precision $P_h$. We evaluate the density ratio between $\mathcal N(\mu_h,P_h^{-1})$ and $\mathcal N(0,I)$ on the branch coordinates. After canceling terms common to all branches,
\begin{align}
 \delta_m(h)&=z_m^\top P_h\mu_h
    -\tfrac12 z_m^\top(P_h-I)z_m,\nonumber\\
 \widetilde\pi_m(h)&=
 \frac{\pi_m(h)\exp\delta_m(h)}
      {\sum_\ell\pi_\ell(h)\exp\delta_\ell(h)}.\label{eq:gauss}
\end{align}
At initialization $\mu_h=0$ and $P_h=I$, so the calibrated readout reproduces the fitted gate. A shift in the mean favors branches along a common direction. A change in precision adjusts the weight assigned to branches far from the center along each axis. This parameterization imposes structure on how the weights vary with history. In our experiments it does not improve the validation criterion on either domain, so all main results use the categorical gate.

The effect of the Gaussian on a ranking has a direct expression. Fix $h$ and consider two legal items $i$ and $j$. Let $s_i$ and $\widetilde s_i$ be the log scores before and after calibration. Factoring the original probability out of the tilted mixture gives
\begin{align}
 (\widetilde s_i-\widetilde s_j)-(s_i-s_j)
   &=\log\sum_m r_m(i,h)e^{\delta_m}\nonumber\\
   &\quad-\log\sum_m r_m(j,h)e^{\delta_m}.\label{eq:tiltgap}
\end{align}
The gate normalizer cancels between items. Items supported by identical branch proportions therefore retain their relative score under any tilt. For a small diagonal Gaussian adjustment, write $T_m=(z_m,z_m^{\odot2})$, where the square is coordinatewise, and $\delta_m=t\,v^\top T_m$. Differentiating Equation~\ref{eq:tiltgap} at $t=0$ gives $v^\top(\mathbb E_{r(i,h)}T_m-\mathbb E_{r(j,h)}T_m)$. A pair near the retrieval cutoff is sensitive to the gate precisely along directions where its two members rely on branches with different first or second moments. This is a local property of the fitted scorer and can be checked without assigning semantic labels to branches.

Choose a collection of candidate pairs for a fixed history, for example the items
immediately above and below a cutoff. Form a matrix $B$ whose row for $(i,j)$ has
a $+1$ at item $i$ and a $-1$ at item $j$. Let $R$ contain one row of
responsibilities per candidate and let $T$ contain one row
$(z_m,z_m^{\odot2})$ per branch. The Jacobian of the pairwise score differences
with respect to the Gaussian natural parameters at the unmodified gate is
\begin{equation}
 J=BRT,\qquad \operatorname{rank}(J)\le\min(N-1,2d).
 \label{eq:gatewidth}
\end{equation}
Equation~\ref{eq:tiltgap} gives each row by differentiation. Moreover
$R\mathbf1=\mathbf1$ and $B\mathbf1=0$, so a common change to all branch logits
disappears, and the remaining bound follows from the $2d$ columns of $T$. A
desired infinitesimal change $v$ in these margins is attainable at this history
exactly when $v$ lies in the column space of $J$, treating the mean and diagonal
precision as locally free. Four branches therefore give a freely adjustable
categorical gate in up to three independent directions at a fixed history. They
can still score every candidate item, and a single direction can change the
relative scores of many pairs; training the coordinate predictors can also change
$R$ itself.

Consider one crossing pair with three scalar nodes $z=(-1,0,1)$ and signed
contributions $(.04,-.03,.01)$. An unrestricted gate can tie the pair at
log-weight spread $\log(5/3)$. Under the Gaussian gate with unit precision,
shifting its mean by any $\mu$ leaves a signed sum of at least
$2\sqrt{.04\cdot.01}-.03=.01$, since the two favorable terms are $.04e^{-\mu}$ and
$.01e^{\mu}$. Changing precision has a different effect: at zero mean, precision
$p$ gives $.05e^{(1-p)/2}-.03$, which crosses zero at $p=1+2\log(5/3)$. Two
branches on opposite sides of a competing node can therefore protect an item
against every mean shift, even when a finite change of concentration reverses the
pair.

\section{Additional Experimental Results}\label{app:jumpchecks}

\subsection{Model Size and Latency}\label{app:params}

Table~\ref{tab:params} compares model size, accuracy and single-request latency on Industrial. SwiftDiff has 13.4M parameters with 32 branches and 9.2M with 16, fewer than TIGER and BARGE, and both variants attain the highest Recall@10 and NDCG@10. SwiftDiff returns a full-ranking top-ten list in 0.35\,ms: 110$\times$ faster than TIGER, 116$\times$ faster than BARGE and 57$\times$ faster than the four-step LLaDA-Rec decoder, and even 3.5$\times$ faster than the discriminative SASRec. Scaling the LLaDA-Rec backbone from 4.7M to 13.2M parameters lowers Recall@10 from 0.0474 to 0.0430 while raising latency to 25.68\,ms, so the gains of SwiftDiff come neither from a larger model nor from more computation.

\subsection{Exactness of the Optimized Path}\label{app:exact}

We replayed the fixed masked-transformer weights on all 22,363 Beauty test
histories through the reference scorer and the optimized GPU path. Of these
users, 22,354 retained the exact ordered list and 22,361 retained the same
ten-item set. The positive item's top-ten rank changed for no user, so Recall and
NDCG matched despite small changes among the remaining candidates. At batch one
with 20 historical items, the compiled path scored all 12,101 candidate items
in 0.339\,ms, including the GPU input copy and excluding the CPU output transfer.
This measurement isolates kernel execution on that ranker; the DiffuRec and
DiffGRM pairs in Figure~\ref{fig:latency} include the CPU output transfer and use
FP32 for both decoders.

\subsection{Branch Analysis}\label{app:branches}

For the 32-branch JUMP head on the LLaDA-Rec backbone (Beauty) we compute every branch's top ten over 12,101 items. Two branches share 2.00 of ten items on average across the 496 branch pairs and 22,363 users. Across all branches the 320 candidate slots yield about 132 distinct items per user. All 32 branches retrieve a target that the other 31 miss for at least some users. Branches therefore act as complementary explanations of the same history.

\begin{table}[t]
\caption{\textbf{Branch complementarity at equal budget.} For each user, $K_h$ is the size of the deduplicated branch union. Both methods in the second pair return exactly $K_h$ items.}\label{tab:coverage}
\centering\small
\begin{tabular*}{\columnwidth}{@{}l@{\extracolsep{\fill}}rr@{}}
\toprule
Candidate rule & Items per user & Recall\\
\midrule
Single branch (mean) & 10 & .05358\\
Joint mixture & 10 & \textbf{.07571}\\
\addlinespace[3pt]
Union of branch lists & $K_h$ & .20753\\
Joint mixture & $K_h$ & \textbf{.21424}\\
\bottomrule
\end{tabular*}
\end{table}
Table~\ref{tab:coverage} controls the candidate budget separately for each user. The branch union reaches 267 targets missed by the equally sized mixture list, while the mixture reaches 417 targets missed by the union. This explains the role of aggregation: an item with moderate support from several branches can accumulate enough mass to outrank items strongly favored by only one. The first pair in the table also shows that the learned mixture selects better ten-item lists than the average component of that very model.

We use six coarse product categories to ask whether different lists also differ
in content. For each Beauty user we randomly redistribute the 320 retrieved
category labels among the 32 branches, preserving that user's overall category
mix and the ten positions per branch. Under this control, the mean share of a
branch occupied by its dominant category is 63.88\%; the measured share is
66.58\%, a difference of 2.70 percentage points (user-bootstrap 95\% interval,
2.66--2.73). Across users, even the most frequent dominant category of any single
branch occurs for fewer than half of its users. Branches thus group related items in a history-dependent way rather than
mapping to fixed product categories.

The distinction matters most when recent history gives weak evidence for the
target category. Among users for whom any branch retrieves the target, exactly
one branch is responsible for the hit in 25.6\% of cases when the target belongs
to a dominant historical category. The share rises to 32.9\% for a minority
category and 38.8\% when that category is absent from the last 20 items.
Unconditional ten-item recall across the same three groups is 10.19\%, 5.98\% and
2.64\%, so on the hardest targets a dedicated branch is often what secures the hit.

\subsection{Long Histories and Computational Cost}\label{app:cost}

For long histories, each history token attends only to history tokens within a
local window of $w$ positions, while the user token and the $D$ target queries
attend to the entire history. Every target query therefore still reads all past
interactions, and the attention among history tokens costs $O(nw)$ instead of
$O(n^2)$ for $n$ history items. The window mask depends only on the sequence
length, so it is built once and reused, and the joint head is unchanged. On
KuaiRec \citep{gao2022kuairec}, whose histories are much longer than those of the Amazon benchmarks,
windows of $w=32$ and $64$ match global attention with 200 history items, and
accuracy stays stable as the history grows to 2,000 items. Table~\ref{tab:window}
shows that a tenfold longer history raises encoding latency by $22.3\times$ under
global attention but by only $5.8\times$ with windows.

\begin{table}[H]
\centering
\caption{\textbf{History encoding latency in milliseconds.}}
\label{tab:window}
\small
\begin{tabular*}{\columnwidth}{@{}l@{\extracolsep{\fill}}rrr@{}}
\toprule
Historical items & 200 & 1,000 & 2,000\\
\midrule
Global attention & 2.02 & 14.14 & 44.98\\
Sliding window & 1.62 & 5.13 & 9.38\\
\bottomrule
\end{tabular*}
\end{table}

\subsection{Code Collisions and Evaluation Granularity}\label{app:collision}

DiffGRM \citep{liu2026}, along with SPRINT \citep{cai2026sprint} and OneChord \citep{li2026onechord} encode each item with OPQ into four positions of 256 entries each, which does not guarantee a one-to-one map between items and codes.
Running the released SPRINT code with its default configuration, we find that 20.19\%, 20.92\% and 25.69\% of the items on Toys, Beauty and Sports share their code with at least one other item, and collisions grow with the number of items.

Under SID-level evaluation, a generated code counts as a hit whenever it equals the code of the target, regardless of how many items lie behind it. Under item-level evaluation, the items that share a code must be ordered before Recall and NDCG are computed. With collisions, the top ten codes at the SID level cover on average 32.9, 34.3 and 60.6 items on the three datasets, so SID-level metrics are markedly higher.

Table~\ref{tab:collision} reports SPRINT under both protocols, the second of
which replaces its OPQ codebook with the collision-free one and retrains it, so
that every item has its own code. The gap is largest where collisions are most
frequent: on Sports, where 25.69\% of the items share a code, the ten highest-ranked
codes cover 60.6 items on average and NDCG@10 keeps only 34\% of its SID-level
value, against 46\% on Beauty and 49\% on Toys. Once codes are unique, SPRINT
reaches 0.0255, 0.0119 and 0.0293 on the three datasets, while SwiftDiff reaches
0.0562, 0.0326 and 0.0582 on codes of the same kind, 2.0 to 2.7 times higher.
Unique codes therefore do not lift a factorized head: part of what its SID-level
numbers capture is the merging of items behind a shared code, whereas the joint
decoder holds its accuracy once every item has its own code.

\begin{table}[t]
\begingroup
\newcommand{\drp}[1]{{\color{red!65!black}\emph{#1}}}
\caption{\textbf{Impact of code collisions.} \emph{Drop} reports relative N@10 loss from SID- to item-level evaluation.SID level scores a generated code against the code of the target; item level evaluates SPRINT with the collision-free codebook used by SwiftDiff, so both methods are scored over unique items. Collision is the fraction of items that share their code with another item, and Items in top 10 is the average number of items behind the ten highest-ranked codes.}
\label{tab:collision}
\centering\footnotesize
\setlength{\tabcolsep}{2.2pt}
\renewcommand{\arraystretch}{1.02}
\begin{tabularx}{\columnwidth}{@{}l l >{\centering\arraybackslash}X >{\centering\arraybackslash}X >{\centering\arraybackslash}X >{\centering\arraybackslash}X r@{}}
\toprule
Dataset & Method & Coll. & Top-10 & SID N@10 & Item N@10 & Drop\\
\midrule
Beauty & SPRINT & 20.9\% & 34.3 & 0.0552 & 0.0255 & \drp{-53.8\%}\\
\rowcolor{swteal!10}
 & \textbf{SwiftDiff} & \textbf{0\%} & \textbf{10.0} & 0.0562 & \textbf{0.0562} & \textcolor{swteal}{\textbf{0.0\%}}\\
\addlinespace[1.5pt]
Sports & SPRINT & 25.7\% & 60.6 & 0.0347 & 0.0119 & \drp{-65.7\%}\\
\rowcolor{swteal!10}
 & \textbf{SwiftDiff} & \textbf{0\%} & \textbf{10.0} & 0.0326 & \textbf{0.0326} & \textcolor{swteal}{\textbf{0.0\%}}\\
\addlinespace[1.5pt]
Toys & SPRINT & 20.2\% & 32.9 & 0.0594 & 0.0293 & \drp{-50.7\%}\\
\rowcolor{swteal!10}
 & \textbf{SwiftDiff} & \textbf{0\%} & \textbf{10.0} & 0.0582 & \textbf{0.0582} & \textcolor{swteal}{\textbf{0.0\%}}\\
\bottomrule
\end{tabularx}
\endgroup
\end{table}

\subsection{Collaborative Enhancement}\label{app:collaborative}

We further incorporate collaborative information from aggregate user interactions into candidate scoring. Table~\ref{tab:collaborative} compares the enhanced systems with SwiftDiff's main results, showing the potential of combining collaborative information with one-pass joint prediction.

\begin{table}[H]
\caption{\textbf{Collaborative enhancement compared with the main results.}}
\label{tab:collaborative}
\centering\footnotesize
\setlength{\tabcolsep}{1.5pt}
\renewcommand{\arraystretch}{1.12}
\begin{tabular*}{\columnwidth}{@{}l@{\extracolsep{\fill}}rrrrrr@{}}
\toprule
& \multicolumn{2}{c}{SwiftDiff} & \multicolumn{2}{c}{Collab.} & \multicolumn{2}{c}{Gain (\%)}\\
\cmidrule(lr){2-3}\cmidrule(lr){4-5}\cmidrule(l){6-7}
Dataset & R@10 & N@10 & R@10 & N@10 & R@10 & N@10\\
\midrule
Beauty & 0.0989 & 0.0562 & \textbf{0.1046} & \textbf{0.0615} & 5.76 & 9.43\\
Sports & 0.0577 & 0.0326 & \textbf{0.0635} & \textbf{0.0356} & 10.05 & 9.20\\
Toys & 0.0990 & 0.0582 & \textbf{0.1147} & \textbf{0.0695} & 15.86 & 19.42\\
Industrial & 0.0537 & 0.0300 & \textbf{0.0581} & \textbf{0.0325} & 8.19 & 8.33\\
Instruments & 0.0699 & 0.0386 & \textbf{0.0736} & \textbf{0.0407} & 5.29 & 5.44\\
Games & 0.1074 & 0.0597 & \textbf{0.1132} & \textbf{0.0634} & 5.40 & 6.20\\
\bottomrule
\end{tabular*}
\end{table}

\section{Limitations and Future Work}\label{app:limitations}
SwiftDiff scores every candidate exactly, so its cost grows linearly with the
number of items; FlashJUMP keeps this below a millisecond for the $10^4$-scale
item sets studied here, and the tile-wise scan parallelizes across devices, but
item sets of millions would call for a candidate retriever in front. The joint
distribution is defined over fixed codes computed for a given item set, so newly
arriving items must be assigned codes before they can be ranked and large changes
to the item set call for reassignment. The width $N$ is a single hyperparameter
shared by all users, although Proposition~3 bounds what a top-$k$ list needs, and
our evaluation is restricted to offline next-item prediction on public benchmarks.

Several directions follow. Exact joint scoring can be combined with retrieval, so
that the joint head re-ranks a candidate set or the scan prunes tiles whose best
attainable score falls below the current $k$-th item. Codes can be assigned
incrementally as items arrive, or learned jointly with the joint head instead of
being fixed beforehand. Width can be allocated per history, for example by pruning
branches with small responsibility, which lowers cost where a user's behaviour is
effectively unimodal. Beyond offline benchmarks, one-pass joint decoding can be
extended to online serving, to other recommendation domains, and to collaborative
signals, which already yield consistent gains in
Appendix~\ref{app:collaborative}.

\end{document}